\documentclass[letterpaper]{article} %
\usepackage{aaai2027}  %
\usepackage[hyphens]{url}  %
\usepackage{graphicx} %
\usepackage{natbib}  %
\usepackage{caption} %
\usepackage{subcaption}
\usepackage{algorithm}
\usepackage{algorithmic}

\usepackage{newfloat}
\usepackage{listings}
\DeclareCaptionStyle{ruled}{labelfont=normalfont,labelsep=colon,strut=off} %
\floatstyle{ruled}
\newfloat{listing}{tb}{lst}{}
\floatname{listing}{Listing}

\usepackage{booktabs}

\usepackage{amsmath}
\usepackage{amsthm}
\usepackage{amsfonts}
\newtheorem{definition}{Definition}
\newtheorem{proposition}{Proposition}
\newtheorem{remark}{Remark}
\newtheorem{assumption}{Assumption}
\newtheorem{theorem}{Theorem}
\newtheorem{corollary}{Corollary}

\title{Keeping the Core: Dynamic Fair and Stable Cost Sharing for Freight Forwarding}
\author{
    Shih-Fen Cheng\corresponding\ and Pang-Jin Tan
}
\affiliations{
    School of Computing and Information Systems\\
    Singapore Management University, Singapore\\
    \{sfcheng, pjtan\}@smu.edu.sg
}

\newtheorem{lemma}{Lemma}
\begin{document}

\maketitle

\begin{abstract}
Independent logistics providers increasingly pool shipments on shared platforms to cut costs none could lower alone. Because a provider changes another's cost only on a tradelane they share, the induced cost game is \emph{graphical}, and it forms \emph{dynamically} as providers join over time. Charging each its Shapley cost, its average marginal contribution over every order in which providers could join, is fair but need not be \emph{stable} (a subgroup may be charged more than serving itself costs, and break away) or \emph{consistent} (a newcomer may raise an incumbent's charge). We formulate the \textit{Dynamic Stable and Fair Allocation Problem (DSFAP)}: each provider pays its Shapley cost minus the smallest non-negative subsidy that restores both. Where budget-balanced online cost sharing secures \emph{individual} rationality, this subsidy buys a \emph{coalitional} guarantee: no group is ever overcharged. A two-stage rule minimizes total subsidy (a linear program), then breaks ties toward the Shapley value (a quadratic program); we prove all three properties hold at every step, and show that under a slack condition on each arrival a stable allocation stays stable when carried forward. The tradelane structure is what makes the exact rule scale: Shapley values decompose per lane and cache across arrivals, and stability is certified without enumerating coalitions, since the search for an overcharged group becomes inference on a tradelane factor graph, exponential in the elimination order's width. On synthetic 30-provider freight platforms it runs in seconds on average in the two 15-lane markets and about $20$ minutes in the three-lane market, needs average closing subsidies of only $1$--$7\%$ of total cost, and it alone stays fair, stable, and consistent against sequential-Shapley, fairest-core, cost-of-stability, and online marginal-cost baselines. Runs with $1{,}280$ providers, at most ten per lane, average about $33$ minutes.
\end{abstract}

\begin{links}
    \link{Code}{https://github.com/sfcheng-research/aaai-2027-reproduction}
\end{links}

\section{Introduction}

Independent organizations increasingly collaborate to cut costs none could lower alone, pooling resources to fill spare capacity and share fixed overhead. In freight transportation, this \emph{horizontal collaboration}, which consolidates partially filled shipments across carriers and forwarders, is among the most promising levers for cutting both cost and emissions~\cite{cruijssen2007horizontal,gansterer2018collaborative}. The gains materialize only if participants agree how to divide them: a collaboration unravels the moment a member feels overcharged or finds it cheaper to go alone.

\begin{figure}[t]
\centering
\includegraphics[width=3in]{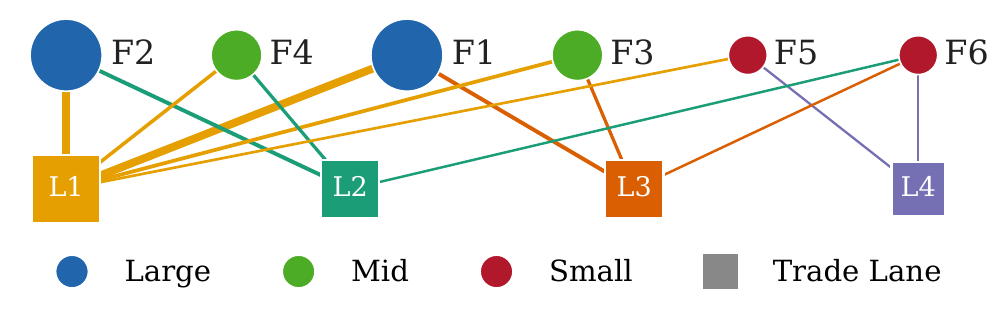}
\caption{The platform as a bipartite agent--lane graph: forwarders (circles, by role) connect to the tradelanes they operate (squares); arc width scales with shipment volume. Two forwarders affect each other's cost only through a \emph{shared} lane, a decomposable structure our approach exploits.}
\label{fig:platform}
\end{figure}

We study collaboration organized by a \emph{logistics service platform} that aggregates the demand (transport requests) and supply (container capacity) of independent providers, jointly matching requests to containers so that partially filled ones are consolidated and total cost drops below that of isolated operation. Such aggregation is already how operating platforms work: Flock Freight pools compatible partial loads from different shippers into shared truckloads~\cite{flockfreight2025}, Leaf Logistics coordinates shippers' networks into joint forward contracts~\cite{leaflogistics2023};
liner carriers pool container slots the same way~\cite{chen2022bilateral}. A defining feature of these settings is \emph{locality}: since consolidation happens lane by lane, a provider changes another's cost only if the two share a tradelane, giving the cost function an explicit \emph{graphical}, tradelane-centric structure (Figure~\ref{fig:platform}).

Dividing the pooled savings fairly and stably is itself a cooperative-game problem. The Shapley value formalizes fairness as an agent's average marginal contribution across the orders in which the coalition could form; the core captures stability, admitting only allocations that no subgroup can beat by breaking away~\cite{shapley1953value,gillies1959solutions}. Both were developed for \emph{static} games, but real platforms grow \emph{dynamically}, as providers join at different times. Sequential arrival adds a requirement beyond per-step fairness and stability, namely \emph{consistency}: an incumbent's cost should never rise just because a newcomer joined. These goals often conflict and can require external subsidies to hold at once.

Charging the Shapley value directly is in general neither stable nor consistent: it may fall outside the core, leaving some sub-coalition overcharged and ready to break away, and a newcomer's arrival can raise an incumbent's Shapley cost. We instead charge each agent its Shapley cost minus the smallest non-negative subsidy that restores stability and keeps every incumbent's cost non-increasing, so no agent ever pays more than its Shapley share. This pursues a different objective from budget-balanced \emph{online cost sharing}, whose \emph{incentives-for-early-arrival} (I4EA) line~\cite{zhao2026online,zhang2025incentives,ge2026fair} targets \emph{individual} rationality under exact budget balance. We aim instead at \emph{core} stability: the guarantee that no group of members is ever collectively overcharged. Securing it may require charging the agents less than the grand-coalition cost, the shortfall being a minimal total subsidy in the spirit of the cost of stability~\cite{bachrach2009cost}. We thus trade exact budget balance for this coalitional guarantee, and keep the subsidy as small as possible.

The cheapest subsidy is rarely unique, and the choice matters dynamically: today's allocation constrains tomorrow's, so different tie-breaks send the trajectory down different paths. We break ties toward the allocation closest to the Shapley value, and prove the resulting rule stable and consistent at every step, with equal treatment of equals and zero cost for null players under the history conditions of Proposition~\ref{prop:fairness}.

Together, the formulation and its scalable exact computation let us model how a real logistics service platform prices and shares costs as members join over time. Our contributions are:
\begin{enumerate}
    \item We formulate the \textit{Dynamic Stable and Fair Allocation Problem (DSFAP)} for dynamic cost-sharing games with graphical structure, and give a two-stage rule, a minimum-subsidy linear program (LP) followed by a minimum-norm quadratic program (QP) closest to the Shapley value, which we prove core-stable, consistent, and fair at every step.
    \item We show consistency turns the core into a \emph{basin of attraction}: under a slack condition on each arrival, an allocation once stable stays stable as agents join if incumbents keep their quotes and each newcomer pays the change in total cost, a dynamic-stability structure with no static analogue.
    \item We make the exact mechanism scalable by exploiting the tradelane structure in two computations: (a)~Shapley evaluation, via a per-tradelane decomposition and incremental caching across arrivals; and (b)~stability certification: constraint generation reduces core inequalities to an exact separation oracle that frames overcharged coalition search as maximum-\emph{a-posteriori} inference on the tradelane factor graph, solved via variable elimination in time exponential in the elimination order's width.
    \item Experiments on a freight forwarding platform characterize the mechanism's subsidies across market structures, benchmark it against sequential-Shapley, fairest-core, cost-of-stability, and online marginal-cost baselines, test its sensitivity to arrival order, and quantify the accelerations that make the exact mechanism practical at scale.
\end{enumerate}

\section{Related Work} \label{sec:related}

\paragraph{Online cooperative games and early arrival.}
Closest to our work is the research on \emph{incentives for early arrival} (I4EA) for \emph{online} cooperative games, where agents arrive in unknown order and each increment is split immediately and irrevocably among those present~\cite{zhao2026online,zhang2025incentives,ge2026fair}. It asks for \emph{online individual rationality} (OIR), a non-increasing share as others join (exactly our consistency), plus an incentive for early arrival and \emph{Shapley fairness} in expectation over a uniformly random arrival order. Zhao et al.~\shortcite{zhao2026online} established these for value sharing (not every monotone game admits them), Zhang et al.~\shortcite{zhang2025incentives} for every monotone \emph{cost} function via a budget-balanced mechanism, and Ge et al.~\shortcite{ge2026fair} refine fairness within each order. This line targets \emph{individual} rationality under exact budget balance, a different objective from ours. DSFAP instead enforces core stability at every step, beyond the Shapley value's reach, paying for it with minimal subsidies while still guaranteeing OIR consistency and Shapley-anchored fairness; we leave strategy-proof early arrival to future work.

\paragraph{Stability, fairness, and subsidies.}
The Shapley value~\cite{shapley1953value} and the core~\cite{gillies1959solutions} are the central fairness and stability concepts; convex games have non-empty cores containing the Shapley value~\cite{shapley1971cores}, but this fails in general. Distinguished core allocations include the nucleolus~\cite{schmeidler1969nucleolus} and the \textit{fairest core}~\cite{nguyen2015fairest}, the one closest to the Shapley value. When the Shapley value lies outside the core, external payments may be needed: Bachrach et al.~\shortcite{bachrach2009cost} introduced the \textit{cost of stability}, the minimum stabilizing subsidy, later extended to restricted cooperation~\cite{meir2011subsidies}. These static works add a lump-sum subsidy to the grand coalition; we instead distribute subsidies at the agent level, so no agent pays more than its Shapley cost, and jointly enforce stability and consistency dynamically.

\paragraph{Core-selecting payment rules.}
The same geometry, moving an allocation just far enough to reach the core while staying closest to a fair reference, underlies core-selecting package auctions~\cite{day2008core}. When Vickrey-Clarke-Groves (VCG) prices fall below the core, Day and Raghavan's~\shortcite{day2007fair} minimum-revenue core raises total payment as little as possible (an $\ell_1$ objective), and Day and Cramton's~\shortcite{day2012quadratic} quadratic rule then selects the $\ell_2$-closest core point to VCG among those optima. Our two-stage rule is the cost-game mirror: stage one minimizes total subsidy $E^*$ ($\ell_1$), stage two takes the $\ell_2$-closest allocation to the Shapley value on that face~\cite{bosshard2021shapley}. While games studied in the literature are static and one-shot, ours runs the selection over sequential arrivals under a consistency constraint with no auction analogue.

\paragraph{Dynamic allocation and Shapley computation.}
Dynamic solution concepts ask that an agent's share not worsen as the coalition grows: Sprumont's \textit{population monotonic allocation schemes}~\shortcite{sprumont1990population} exist only for restricted games. Computationally, exact Shapley evaluation is \#P-complete~\cite{deng1994complexity}, motivating polynomial methods for structured games~\cite{ieong2005marginal}; we instead reuse \emph{exact} Shapley values incrementally across arrivals. Certifying core stability instead faces exponentially many coalition constraints, classically met by constraint (row) generation with a separation oracle~\cite{drechsel2010computing}; the complexity of such core-based concepts over compactly represented games is likewise well studied~\cite{greco2009complexity,ieong2005marginal}.

\paragraph{Collaborative logistics.}
Cooperative game theory is widely applied to logistics collaboration: Krajewska and Kopfer~\shortcite{krajewska2006collaborating,krajewska2008horizontal} modeled freight forwarding and its horizontal cooperation with Shapley sharing, Lozano et al.~\shortcite{lozano2013cooperative} compared Shapley with core allocations, and Schulz and Uhan~\shortcite{schulz2010sharing} show that the Shapley value belongs to the least core for a class of supermodular cost games arising from scheduling; Agarwal and Ergun~\shortcite{agarwal2010network} design network and allocation mechanisms for liner-shipping carrier alliances; Guajardo and R{\"o}nnqvist~\shortcite{guajardo2016review} survey the area, and more recent work continues to design gain-sharing rules for specific collaborative operations, such as Hezarkhani et al.~\shortcite{hezarkhani2019gainsharing} for urban consolidation centers. For last-mile delivery, Handoko et al.~\shortcite{Handoko_tase_2016} balance economic and environmental objectives in an auction, and Agussurja et al.~\shortcite{agussurja_aaai_2016} minimize the subsidy for a stable, Shapley-proportional allocation of routing profits. Building on a packing model for shared container capacity~\cite{tan_ssci_2023}, Tan et al.~\shortcite{tan2024ffcp} introduced collaborative freight forwarding with Shapley cost allocation in a static setting, which motivates the dynamic game we study. Tan and Cheng~\shortcite{iccl_2025} model the platform as a player in container consolidation and minimize the subsidy needed to deter coalition deviations. Across this literature, mechanisms address fairness or stability, sometimes jointly, in static settings; none jointly guarantee fairness and \emph{core} stability with consistency under dynamic arrivals.

\section{Collaboration Platform and Its Cost Game} \label{sec:platform}

Freight forwarders purchase container capacity from ocean carriers and resell it to shippers. Because demand is uncertain, a forwarder often over-procures on some routes while under-procuring on others; a platform lets forwarders pool requests and capacity across routes, consolidating Less-than-Container-Load (LCL) shipments to cut total cost.

Consolidation happens within a route (we use route and \emph{tradelane} interchangeably), grounding the locality from the introduction: forwarders sharing no lane are cost-independent, and the interaction is the bipartite agent--lane graph of Figure~\ref{fig:platform}. Section~\ref{sec:costgame} formalizes the per-lane cost decomposition that Section~\ref{sec:scalable} exploits.

\subsection{Cooperative Cost Games}

A transferable-utility (TU) cost game is a pair $(N, v)$, where $N = \{1, \ldots, n\}$ is the set of agents and $v : 2^N \to \mathbb{R}$ with $v(\emptyset) = 0$ gives the minimum cost for each coalition $S$ to accomplish its task. A cost allocation $\mathbf{x} \in \mathbb{R}^n$ is \emph{efficient} if $\sum_{i \in N} x_i = v(N)$. Stability is captured by the \textit{core}, the efficient allocations no coalition can beat:
\begin{equation}
\mathrm{Core}(N, v) = \Big\{ \mathbf{x}\ \text{efficient} : \sum_{i \in S} x_i \le v(S)\ \forall S \subseteq N \Big\}.
\end{equation}
The core may be empty and, when non-empty, typically contains many allocations. The \emph{Shapley value} is the unique allocation satisfying efficiency, symmetry, the null-player property, and additivity:
\begin{equation} \label{eq:shapley}
\phi_i(v) = \sum_{S \subseteq N \setminus \{i\}} \frac{|S|!\,(n-|S|-1)!}{n!} \big[ v(S \cup \{i\}) - v(S) \big].
\end{equation}
It is the standard fair share; whether it can also be kept stable and consistent as agents arrive over time is the question Section~\ref{sec:model} takes up.

\subsection{The Freight Forwarder Cost Game} \label{sec:costgame}

Our cost game is motivated by the collaborative freight forwarding of Tan et al.~\shortcite{tan2024ffcp}, but is structured differently. Their model relates agents through a general graph; ours is the bipartite agent--lane graph of Figure~\ref{fig:platform}, which exposes the decomposable structure directly and is what the dynamic analysis needs. Each forwarder $f$ brings transport requests (each a volume on a required tradelane) and container services (each a per-container cost and supply). For a coalition $\tilde{F}$, $v(\tilde{F})$ is the minimum cost of serving the pooled requests with the pooled containers, each request loaded into one container and no container over capacity; it is \emph{subadditive}, since merging coalitions can only help. %
On lane $\ell$, requests carry volumes $\{w_r\}$ and containers share capacity $w_{\max}$; for a coalition $S$, its pooled per-container costs are sorted $c_1 \le c_2 \le \cdots$ (suppressing dependence on $\ell, S$). Let $n^*_\ell(S)$ be the bin-packing optimum, the fewest capacity-$w_{\max}$ bins holding $S$'s volumes on lane $\ell$. The minimum-cost plan fills these bins with the $n^*_\ell(S)$ cheapest pooled containers:
\begin{equation}
v_\ell(S) = \sum_{j=1}^{n^*_\ell(S)} c_j.
\end{equation}
The cost decomposes per tradelane,
\begin{equation} \label{eq:tl-cost}
v(\tilde{F}) = \sum_{\ell} v_\ell(\tilde{F} \cap F_\ell),
\end{equation}
where $F_\ell$ is the set of forwarders operating on tradelane $\ell$. This form is what makes the dynamic version workable: no coalition value requires solving the full assignment problem, since each lane term is a bin packing that first-fit decreasing (FFD)~\cite{johnson1974worst} approximates in polynomial time (Section~\ref{sec:experiments} quantifies its accuracy), and an arrival simply adds subset costs on its lanes without disturbing the existing ones, as we formalize next.

\section{Dynamic Stable and Fair Allocation} \label{sec:model}

Agents do not all participate from the outset but arrive sequentially over discrete periods $t = 1, 2, \ldots$, one or more per period; we write one arrival per period to keep notation light. Let $N_t = \{1, \ldots, t\}$ be the agents present at time $t$. Their cost game is $(N_t, v_t)$, where $v_t$ is the cost function of Section~\ref{sec:costgame} restricted to the agents in $N_t$: for each coalition $C \subseteq N_t$, $v_t(C)$ is the minimum cost of serving the pooled requests of $C$, obtained by the per-lane decomposition~\eqref{eq:tl-cost}. We write $\phi_i(t) := \phi_i(v_t)$ for the Shapley value at time $t$ and let $\mathbf{x}(t)$ denote the tentative allocation in period $t$. At a closing period $T$, the platform settles accounts: each agent $i$ pays $x_i(T)$ and the platform bears the subsidy owed then.

\begin{assumption}[Persistence] \label{ass:persistence}
For all $t' < t$ and all $C \subseteq N_{t'}$, $v_t(C) = v_{t'}(C)$.
\end{assumption}
The freight game satisfies this by construction, since a later arrival alters no incumbent's requests or services; it underpins the incremental Shapley computation of Section~\ref{sec:scalable}.

\subsection{Desirable Properties}

We seek allocations $\mathbf{x}(t)$ satisfying three properties at every $t$:
\textbf{Stability.} At each $t$, $\mathbf{x}(t)$ should satisfy every core inequality: $\sum_{i \in C} x_i(t) \le v_t(C)$ for all $C \subseteq N_t$. Taking $C = \{i\}$ gives \emph{individual rationality}: no agent pays more than its standalone cost.
\textbf{Consistency.} Each agent's cost should be non-increasing: $x_i(t) \le x_i(t-1)$ for all $i \in N_{t-1}$, $t \ge 2$. In other words, each quote caps the final bill $x_i(T)$ for the realized arrival order. This coincides with the \emph{online individual rationality} (OIR) of online cost-sharing mechanisms~\cite{zhang2025incentives}.
\begingroup
\begin{definition}[Fairness] \label{def:fairness}
\leavevmode\normalcolor
We anchor fairness in the Shapley value in two parts: (i)~no agent pays more than its Shapley cost, and (ii)~symmetric agents pay equally if both are new or had equal charges at $t-1$, and null players pay zero if they are new or had non-negative charges at $t-1$.
\end{definition}\endgroup

\subsection{The Need for Subsidies}

Fairness can conflict with both stability and consistency: the Shapley value may lie outside the core, and new arrivals can shift marginal contributions, raising incumbents' Shapley costs. These conflicts motivate \textit{subsidies}, non-negative external payments $e_i \ge 0$ that help keep the allocation stable and consistent:
\begin{equation} \label{eq:subsidy_def}
x_i(t) = \phi_i(t) - e_i(t),
\end{equation}
large enough for stability and consistency, yet as small as possible to stay close to the Shapley allocation.

\paragraph{Why subsidies rather than budget balance?}
A natural alternative, taken by budget-balanced online cost sharing~\cite{zhang2025incentives}, divides $v_t(N_t)$ exactly with no external payment. Exact division fails us on two counts: when the core is empty, \emph{no} such division is coalitionally stable; and when it is non-empty, selecting the fairest core point can cause incumbents' charges to rise (Table~\ref{tab:baselines}). Our rule instead charges at most $v_t(N_t)$ in total: the charges still sum to $v_t(N_t)$ when the Shapley value is already stable and consistent, but otherwise fall short by the minimum total subsidy $E^*$, which the platform bears. $E^*$ is the cost-game counterpart of the cost of stability~\cite{bachrach2009cost}, tightened by the per-agent Shapley cap and consistency. How it funds $E^*$ (e.g., through membership fees or commission on savings) lies outside our model, so we make no platform-level budget-balance claim; Section~\ref{sec:market} shows $E^*$ stays well below realized savings, so recovery is feasible. A budget-constrained variant is future work.

\subsection{Problem Statement}

\begin{definition}[DSFAP] \label{def:dsfap}
Given $(N_t, v_t)$ with sequential arrivals, the DSFAP at time $t$ chooses subsidies $\mathbf{e}(t)$, and thereby the allocation $x_i(t) = \phi_i(t) - e_i(t)$, minimizing total subsidy subject to stability and consistency:
\begin{align}
E^* = & \min \sum_{i \in N_t} e_i(t) \label{eq:abs_obj} \\
\text{s.t.} \quad & \sum_{i \in C} e_i(t) \geq \sum_{i \in C} \phi_i(t) - v_t(C), \; \forall C \subset N_t \label{eq:abs_stability} \\
& e_i(t) \geq \phi_i(t) - x_i(t-1), \quad \forall i \in N_{t-1} \label{eq:abs_consistency} \\
& e_i(t) \geq 0, \quad \forall i \in N_t. \label{eq:abs_nonneg}
\end{align}
\end{definition}
Constraints~\eqref{eq:abs_stability} and~\eqref{eq:abs_consistency} restate stability and consistency in terms of subsidies; \eqref{eq:abs_nonneg} keeps each charge at or below its Shapley cost. The program is always feasible, since sufficiently large subsidies satisfy every constraint, and its optimum is attained. The program has only $|N_t|$ variables, but its stability constraints range over every proper coalition (exponential in $|N_t|$); Section~\ref{sec:scalable} resolves this.

\section{The Two-Stage Rule and Its Guarantees} \label{sec:rule}

We solve the DSFAP at each step with a two-stage rule. Stage one is the minimum-subsidy LP~\eqref{eq:abs_obj}--\eqref{eq:abs_nonneg}. Because the allocation $x_i(t)$ becomes a parameter of the consistency constraints at $t+1$, distinct optima of this program send the trajectory down divergent paths; stage two selects among them.

\subsection{Minimum-Norm Selection}

Holding the total subsidy at its stage-one value $E^*$, stage two minimizes the sum of squared subsidies:
\begin{align}
\min \quad & \sum_{i \in N_t} e_i(t)^2 \label{eq:qp_obj} \\
\text{s.t.} \quad & \eqref{eq:abs_stability}\text{--}\eqref{eq:abs_nonneg}, \quad \sum_{i \in N_t} e_i(t) = E^*. \label{eq:qp_budget}
\end{align}
This convex QP optimizes over the face of subsidy-LP optima; it \emph{selects} within that set rather than replacing the stage-one objective. Because $\sum_i e_i^2$ is strictly convex on a non-empty polytope the optimum is unique, and since $\mathbf{x}(t) = \boldsymbol{\phi}(t) - \mathbf{e}(t)$, it is the minimum-subsidy allocation closest to the Shapley value in Euclidean distance. Each quote caps the agent's later charges, so this choice constrains later allocations. Dropping the fixed total in~\eqref{eq:qp_budget} and minimizing $\sum_i e_i^2$ over the remaining constraints gives a different rule whose optimum can spend strictly more than $E^*$ at that step, by $33\%$ on a three-agent instance (Appendix~\ref{app:qponly}).

\subsection{Guarantees}

The two stages thus define a single-valued rule. The first part of fairness, the cap $x_i(t) \le \phi_i(t)$, holds by construction. The next proposition adds the two dynamic guarantees.

\begin{proposition}[Stability and consistency] \label{prop:stable-consistent}
Let $\mathbf{e}(t)$ be returned by the two-stage rule and $\mathbf{x}(t) = \boldsymbol{\phi}(t) - \mathbf{e}(t)$. Then at every $t$: \emph{(a)}~$\sum_{i \in C} x_i(t) \le v_t(C)$ for every $C \subseteq N_t$, so $\mathbf{x}(t)$ is stable under the external subsidy $E^* = v_t(N_t) - \sum_i x_i(t) \ge 0$~\cite{bachrach2009cost}; and \emph{(b)}~$x_i(t) \le x_i(t-1)$ for every incumbent $i \in N_{t-1}$.
\end{proposition}

The rule returns an LP-feasible point, so stability~\eqref{eq:abs_stability} and consistency~\eqref{eq:abs_consistency} hold directly; Shapley efficiency makes the grand-coalition deficit exactly $E^* \ge 0$. The full proof is in Appendix~\ref{app:proofs}. Beyond resisting deviation, the rule reproduces two Shapley distributional axioms, completing fairness.

\begin{proposition}[Fairness axioms] \label{prop:fairness}
At every $t$: \emph{(a) Equal treatment of equals.} If $i, j$ are symmetric in $v_t$ and either both are newly arrived or $x_i(t-1) = x_j(t-1)$, then $x_i(t) = x_j(t)$. \emph{(b) Null player.} If $i$ is a null player in $v_t$ and either is newly arrived or $x_i(t-1) \ge 0$, then $e_i(t) = 0$ and $x_i(t) = 0$.
\end{proposition}

Both follow from symmetry of the two stages' objectives and constraints together with strict convexity of the QP (proofs in Appendix~\ref{app:proofs}). A positive subsidy sacrifices efficiency. Additivity does not carry over, since the subsidy is the argmin of a program whose feasible set depends on $v_t$.

\subsection{Core Basin of Attraction}

Run over a sequence of arrivals, the rule shows more structure. Under persistence a newcomer $f_t$ can destabilize only coalitions containing it: every incumbent coalition $C \subseteq N_{t-1}$ still satisfies $\sum_{i \in C} x_i(t) \le v_t(C)$, since consistency caps each incumbent's charge at its previous (stable) value. More strongly, consistency can turn the core into a \emph{basin of attraction} for carry-forward allocations. Writing $\mu(A) = v_t(A \cup \{f_t\}) - v_t(A)$ for the newcomer's marginal cost and $\sigma(C) = v_{t-1}(C) - \sum_{i \in C} x_i(t-1) \ge 0$ for a coalition's core slack:

\begin{theorem}[Core basin of attraction] \label{thm:basin-main}
Suppose persistence (Assumption~\ref{ass:persistence}) holds and $\mathbf{x}(t-1)$ is stable for $v_{t-1}$. If every coalition $C \subseteq N_{t-1}$ has enough slack to absorb the increase in the newcomer's marginal cost, $\mu(N_{t-1}) - \mu(C) \le \sigma(C)$, then carrying $\mathbf{x}(t-1)$ forward (incumbents unchanged, $f_t$ charged $\mu(N_{t-1})$) yields an allocation satisfying every core inequality of $v_t$, i.e., stable for $v_t$.
\end{theorem}

The condition is non-trivial: bin-packing costs are subadditive but not submodular, so a newcomer's marginal cost against the full incumbent set can exceed that against a sub-coalition. What keeps the basin wide is the slack $\sigma$, which consistency preserves: incumbents' charges cannot rise, so the margin each coalition retains survives to absorb the arrival's perturbation. Our rule reoptimizes rather than carrying $\mathbf{x}(t-1)$ forward, so the theorem alone does not describe the DSFAP solution. Under the slack condition, the carry-forward meets stability~\eqref{eq:abs_stability} and consistency~\eqref{eq:abs_consistency} but breaks the Shapley cap~\eqref{eq:abs_nonneg}, and is then infeasible, whenever an arrival lowers an incumbent's Shapley cost below its standing charge. Corollary~\ref{cor:subsidy-growth-main} restores the link: clipping the carry-forward at the caps gives a feasible point, hence a bound on $E^*(t)$, the optimal subsidy at $t$. Corollary~\ref{cor:invariance-main} iterates the theorem: from a core allocation, while the slack condition holds, stability and consistency need no subsidy, so only the cap can require one.

\begin{corollary}[Subsidy growth at an arrival]\label{cor:subsidy-growth-main}
Under the hypotheses of Theorem~\ref{thm:basin-main}, let $\mathbf{y}$ be the carry-forward of the rule's previous allocation, and let $D_t=\sum_{i\in N_t}\max\{y_i-\phi_i(t),0\}$ be its total excess above the new Shapley caps. Then $E^*(t)\le E^*(t-1)+D_t$. When $D_t=0$, the subsidy cannot rise.
\end{corollary}

The carry-forward preserves the previous shortfall. Clipping charges at their new Shapley caps adds $D_t$ to that shortfall while preserving stability and consistency. Reoptimization can still generate cuts even when $D_t=0$.

\begin{corollary}[Forward invariance]\label{cor:invariance-main}
Start from $\mathbf{x}(t_0-1)\in\mathrm{Core}(v_{t_0-1})$. Suppose persistence and the slack condition of Theorem~\ref{thm:basin-main} hold at every arrival $\tau\ge t_0$, with slack evaluated at the preceding carry-forward allocation. Then each carry-forward allocation lies in $\mathrm{Core}(v_\tau)$.
\end{corollary}

At each step the entrant pays the change in total cost, preserving efficiency, and Theorem~\ref{thm:basin-main} preserves stability.
Complete proofs  are in Appendix~\ref{app:dynamics}. A three-agent example there shows the gap between Theorem~\ref{thm:basin-main} and the DSFAP: the slack condition holds and the carry-forward is stable, yet it breaks the Shapley cap ($D_3=1/3$) and the optimal subsidy rises by $1/6$.

\section{Scalable Computation} \label{sec:scalable}

Operationalizing the DSFAP at each step faces three exponential walls: (a)~the Shapley values $\phi_i(t)$, nominally $O(n\,2^n)$; (b)~certifying stability, whose constraints~\eqref{eq:abs_stability} range over $2^n - 2$ coalitions; and (c)~evaluating coalition costs $v(C)$. The tradelane factorization~\eqref{eq:tl-cost} is the common lever: since every coalition cost is a sum of per-lane bin-packing values over at most $L = \max_\ell |F_\ell|$ agents, it localizes (c), collapses (a) to $2^L$, and reduces (b) to $2^{\mathrm{tw}}$ given an optimal elimination order, exponential in the network treewidth rather than in $n$. Exact bin packing remains NP-hard. A full build has $\sum_\ell 2^{|F_\ell|}$ lane-table entries. The empty subsets cost zero. Each other FFD entry takes time polynomial in its request and container counts, with at most one packing and one sort of container costs. An incremental build adds only subsets containing the newcomer on its lanes. We treat the two remaining computations in turn.

\subsection{Dynamic Shapley Values}

\paragraph{Per-tradelane decomposition.}
Because the Shapley operator is additive and the cost decomposes over lanes, the Shapley value decomposes too.

\begin{proposition}[Tradelane decomposition] \label{prop:tl-decomp}
If $v(\tilde{F}) = \sum_{\ell} v_\ell(\tilde{F} \cap F_\ell)$, then for every forwarder $i$, $\phi_i(v) = \sum_{\ell:\, i \in F_\ell} \phi_i(F_\ell, v_\ell)$, where $\phi_i(F_\ell, v_\ell)$ is the Shapley value of $i$ in the game restricted to $F_\ell$. Consequently all Shapley values can be computed in $O(m\,L\,2^{L})$ time with constant-time lookups in prebuilt lane tables, where $m$ is the number of lanes and $L = \max_\ell |F_\ell|$.
\end{proposition}

Both parts are proved in Appendix~\ref{app:proofs} (lift each $v_\ell$ to $N$ with outside agents as null players, then apply additivity). The exponent is thus the busiest lane, not $n$: on the Concentrated structure with 30 agents (Section~\ref{sec:market}), coalition-cost evaluations drop from $2^{30}$ to $\sum_\ell 2^{|F_\ell|} = 67{,}680$, the largest lane spanning 15 forwarders. Caching helps too: with $Z(N,k,i) = \sum_{|C|=k,\, C \subseteq N\setminus\{i\}} [v(C\cup\{i\}) - v(C)]$ the size-$k$ marginal sums that~\eqref{eq:shapley} weights, persistence lets an arrival extend each incumbent's $Z$ by the newcomer's coalitions alone, cutting evaluations per step by a factor $2n/(n{+}1)$ (Lemma~\ref{lem:caching}, Appendix~\ref{app:proofs}); at $n = 20$ the speedup is measured at $1.58\times$.

\subsection{Certifying Stability Without Enumeration}
\label{sec:separation}

The subsidy program's stability constraints do not decompose (a deviating coalition may mix lanes, and an agent is given one subsidy to cover several lanes). We solve it exactly by \emph{constraint (row) generation} (lines~4--15 of Algorithm~\ref{alg:mechanism}), the standard route to core computation under exponentially many constraints~\cite{drechsel2010computing}: from a relaxation with only non-negativity, consistency, and singleton constraints, repeatedly solve, then find and add the most-violated stability constraint (the \emph{separation problem}) until none is violated. The QP can move to another point on the LP's optimal face, so it retains the LP cuts and repeats this loop with $E^*(t)$ fixed. Correctness holds since the returned point satisfies every constraint yet optimizes a relaxation of the full program. Empirically the loop adds only a handful of cuts, against $2^n - 2$ nominal.

Separation naively scans $2^n$ coalitions. With $x_i = \phi_i - e_i$ the charge $i$ currently bears, constraint~\eqref{eq:abs_stability} is violated by a coalition $C$ exactly when $\sum_{i \in C} x_i - v(C) > 0$, so separation maximizes this violation and its maximizer is the most-overcharged coalition. Writing $z_i \in \{0,1\}$ for membership of agent $i$ in $C$ and expanding $v$ by~\eqref{eq:tl-cost}, that violation is
\begin{equation} \label{eq:sep}
f(z) = \sum_{i} x_i\,z_i - \sum_{\ell} v_\ell\big(\{i \in F_\ell : z_i = 1\}\big),
\end{equation}
a sum of one unary term per agent and one factor per lane.

\paragraph{Variable elimination.}
Every term of~\eqref{eq:sep} involves only a few agents: a unary term one agent, a lane term that lane's forwarders. Maximizing over a single agent's $z_k$ therefore leaves every term without $k$ untouched, so agents can be dropped one at a time~\cite{zhang1994simple,dechter1999bucket}. Fix an elimination order $\pi$. To drop $k$, add up the terms that still involve it, maximize the resulting table over $z_k \in \{0,1\}$, and keep two things: the maximum, now a table over the remaining agents $R_k$ of that group, and a record of which $z_k$ attained it. After $n$ such steps no agent is left, the surviving constants sum to $\nu = \max_z f(z)$, and replaying the records in reverse rebuilds the maximizing coalition (lines~7 and 13 of Algorithm~\ref{alg:mechanism}). This is maximum-a-posteriori inference on the factor graph whose factors are the tradelanes.

\begin{proposition}[Separation complexity] \label{prop:separation}
Along any elimination order $\pi$ no table exceeds $2^{w_\pi+1}$ entries, where the \emph{induced width} $w_\pi = \max_k |R_k|$ is the largest reduced scope elimination leaves behind. Variable elimination therefore solves~\eqref{eq:sep} exactly in $O((n+m)\,2^{w_\pi+1})$ time and space, and over the best order in $O((n+m)\,2^{\mathrm{tw}})$, where $\mathrm{tw} = \min_\pi w_\pi$ is the treewidth of the agent co-occurrence graph. These bounds assume constant-time lookups in prebuilt lane tables.
\end{proposition}

\paragraph{Why treewidth, and when it stays bounded.}
Two agents are adjacent in that graph iff they share a lane, so every lane is a clique and $\mathrm{tw} \ge L - 1$: separation is never cheaper than the busiest lane, and can cost more when lanes interlock instead of overlapping acyclically. It is therefore $\mathrm{tw}$, not $L$, that prices the cross-lane coupling elimination must pay for; since computing it is NP-hard, the oracle orders greedily by min-fill and pays that order's width $w_\pi \ge \mathrm{tw}$, any order being correct and the choice setting the width in the exponent. But $\mathrm{tw} \ge L-1$ also makes bounded lane occupancy a \emph{precondition} for bounded treewidth. Networks that cap lane size and open new lanes as agents arrive can stay bounded, and our sparse generator with $L=10$ does: the measured width is $w_\pi = 9$, \emph{constant} for every tested $n$ from $20$ to $1{,}280$, and the bound per separation call is linear in $n+m$. Fixed-lane market structures instead pack a growing $n$ onto the same lanes, so $L$, and with it $w_\pi$, grows linearly, with measured widths of $0.30$--$0.70\,n$ at $n=30$; the oracle stays exponential in $n$, buying a large constant-factor cut in the exponent, decisive at the studied $n = 30$ but not an asymptotic escape. Hardest is a single very large lane: exact per-lane Shapley gives way to the permutation-sampling estimator of Castro et al.~\shortcite{castro2009polynomial}, and separation has no comparable fallback.

Both computations thus scale with local structure, lane occupancy for Shapley and treewidth for separation, not with a raw $2^n$. Appendix~\ref{app:separation} gives the proofs, the elimination-order construction, and the measured widths.

\subsection{The Mechanism}

Algorithm~\ref{alg:mechanism} assembles the pieces: on each arrival, update the per-lane costs, recompute Shapley values incrementally, solve the subsidy LP and the min-norm QP by constraint (row) generation with the variable-elimination separator, and set the new allocation; cached $Z$-values and allocations carry forward.

\begin{algorithm}[t]
\caption{DSFAP Mechanism}
\label{alg:mechanism}
\begin{algorithmic}[1]
\REQUIRE Arrival sequence $f_1, f_2, \ldots$; per-lane costs $\{v_\ell\}$
\ENSURE Allocations $\mathbf{x}(t)$ for each $t$
\STATE $N_0 \leftarrow \emptyset$; \ $\{Z(N_0, k, i)\} \leftarrow \emptyset$
\FOR{$t = 1, 2, \ldots$}
    \STATE $N_t \leftarrow N_{t-1} \cup \{f_t\}$; update the newcomer's lane tables and $Z(N_t,\cdot,\cdot)$ and set $\phi_i(t)$, $i \in N_t$, incrementally \hfill{\footnotesize (Prop~\ref{prop:tl-decomp})}
    \STATE $\mathcal{C} \leftarrow \{\{i\} : i \in N_t\}$ \hfill{\footnotesize (working constraint set)}
    \REPEAT %
        \STATE $\widehat{\mathbf e}\in\arg\min_{\mathbf e} \sum_i e_i$ s.t.\ \eqref{eq:abs_stability} for $C \in \mathcal{C}$, \eqref{eq:abs_consistency}, \eqref{eq:abs_nonneg} 
        \STATE $C^* \leftarrow \arg\max_C f(z_C)$ (VE sep. on $\boldsymbol\phi(t)-\widehat{\mathbf e}$, \S\ref{sec:separation})
        \STATE \textbf{if} $C^*$ violates \eqref{eq:abs_stability}, add it to $\mathcal{C}$
    \UNTIL{no violation}
    \STATE Fix $E^*(t) \leftarrow \sum_i \widehat e_i$ and retain $\mathcal{C}$.
    \REPEAT
        \STATE $\mathbf{e}^*(t) \leftarrow \arg\min \sum_i e_i^2$ s.t.\ \eqref{eq:abs_stability} for $C \in \mathcal{C}$, \eqref{eq:abs_consistency}, \eqref{eq:abs_nonneg}, $\sum_i e_i = E^*(t)$
        \STATE $C^* \leftarrow \arg\max_C f(z_C)$ (VE on $\boldsymbol\phi(t)-\mathbf{e}^*(t)$)
        \STATE \textbf{if} $C^*$ violates \eqref{eq:abs_stability}, add it to $\mathcal{C}$
    \UNTIL{no violation}
    \STATE $x_i(t) \leftarrow \phi_i(t) - e_i^*(t)$ for all $i \in N_t$
\ENDFOR
\end{algorithmic}
\end{algorithm}

\section{Experiments} \label{sec:experiments}

We generate realistic freight forwarding scenarios; $n$ is stated per experiment ($n = 30$ for the market-structure, arrival-order, and baseline studies, and up to $1{,}280$ forwarders for scalability). Forwarders are \emph{Large} (broad coverage, low per-container rates \$500--650), \emph{Mid} (2--3 routes, \$850--1{,}050), or \emph{Small} (1--2 routes, \$1{,}000--1{,}250). Request volumes are $U(1,29)$~cbm against container capacity $w_{\max} = 30$~cbm (a 20-foot container holds $\approx$33~cbm). The main runs use per-tradelane decomposed FFD costs, incremental Shapley caching, and CPLEX for the LP/QP on a server with 144 logical CPUs (Intel Xeon Gold 6154). The code companion includes the generators, solvers and run records~\cite{cheng2026keepingcorecode}.

FFD rather than exact bin packing evaluates $v(\tilde{F})$: against exact packing it overestimates coalition costs by $0.06\%$ on average, up to $10.6\%$ on a lone standalone cost, and Shapley values differ by up to about $3.1\%$; no subadditivity violation was observed (Appendix~\ref{app:ffd}). The guarantees of Sections~\ref{sec:rule}--\ref{sec:scalable} thus hold exactly for the FFD game when its Shapley values are exact. Shapley values are otherwise exact, except in Homogeneous ($L = 21$) and the $L=28$ runs, where lanes above 16 forwarders use a $4{,}000$-sample permutation estimator. With sampled values the cap uses the computed Shapley value, and separation is exact for the FFD costs. In a separate dense-lane benchmark the estimator's relative error was under $0.7\%$ where an exact reference exists (maximum coordinate error divided by the largest absolute exact value). Unless noted, results average over ten instances resampling demands, rates, and capacities at fixed structure.

We checked the FFD charges at all 600 arrivals in ten Concentrated and ten Fragmented instances. No forwarder paid above its exact standalone cost, and each coalition's overcharge was below $0.6\%$ of its exact cost. Rerunning the same 600 steps with exact costs certified every allocation to numerical tolerance and changed the closing subsidy share, measured against each game's own grand-coalition cost, by at most $0.14$ percentage points (Appendix~\ref{app:ffd}).

\begin{figure}[t]
\centering
\includegraphics[width=3in]{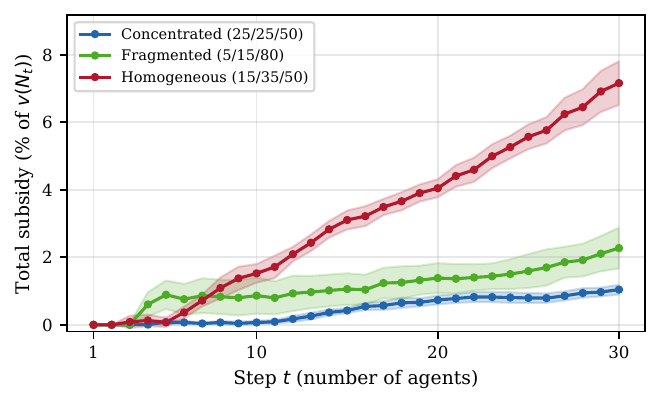}
\caption{Total subsidy $E^*(t)$ (\% of coalition cost $v_t(N_t)$), what closing at $t$ would cost the platform, across three market structures ($n = 30$). Lines are means, bands $\pm 1$ std over ten instances. Legend: nominal Large/Mid/Small shares (\%).}
\label{fig:subsidies}
\end{figure}

\subsection{Impact of Market Structure on Subsidies} \label{sec:market}

We evaluate three market structures at $n = 30$, each with a fixed role mix:
\emph{Concentrated} (8 Large, 8 Mid, 14 Small; 15 lanes), \emph{Fragmented} (2/4/24; 15 lanes), and \emph{Homogeneous} (4/10/16; 3 lanes, maximal overlap).
Figure~\ref{fig:subsidies} reports results, with savings $(\sum_i v_t(\{i\}) - v_t(N_t)) / \sum_i v_t(\{i\})$. Closing-step subsidies as a share of $v_t(N_t)$ stay modest: Homogeneous needs the most ($7.16 \pm 0.65\%$ of coalition cost), as maximal overlap lets many sub-coalitions deviate; Concentrated the least ($1.04 \pm 0.14\%$), as Large players' low rates anchor stability, with Fragmented in between ($2.27 \pm 0.61\%$). The ordering Hom.\ $>$ Frag.\ $>$ Conc.\ holds in all ten instances, and savings as a share of $\sum_i v_t(\{i\})$ follow the same order ($30.5\%$, $27.6\%$, $20.0\%$). For every dollar that cooperation saves, stability costs the platform roughly $16$, $6$, and $4$ cents. Higher-savings structures thus demand higher subsidies: overlap creates both consolidation and deviation incentive.

\subsection{Comparison with Baseline Mechanisms} \label{sec:baselines}

We compare against four baselines: \emph{sequential Shapley} ($\phi_i(t)$, no subsidy); the per-step \emph{fairest core}~\cite{nguyen2015fairest}, the core point closest to $\boldsymbol\phi(t)$; the per-step \emph{cost of stability} (CoS)~\cite{bachrach2009cost}, a lump sum; and \emph{online marginal cost} (Online MC), charging each arrival $v_t(N_t)-v_{t-1}(N_{t-1})$, frozen thereafter. As Table~\ref{tab:baselines} shows, sequential Shapley violates stability and consistency; fairest core and CoS ignore consistency, and Online MC ignores stability.
For fair comparison, we match instances by structure and only report those where the core is non-empty at the final step (this is necessary since fairest core has a Shapley fallback when the core is empty, and this would render the $\ell_2$ metric invalid). Note that even when the core is non-empty at the final step, it is still possible to have intermediate steps where the core is empty (particularly for denser structures), which can lead to violations of stability for fairest core in these steps, and non-zero maxStab\% in Table~\ref{tab:baselines}.

Given the current Shapley values, \emph{capped Shapley} charges the entrant its value and each incumbent the lower of its value and its own last quote under this rule, in one pass. On the unconditioned seeds 42--51 of Section~\ref{sec:market}, this preserves consistency but overcharges a coalition at $208/300$ arrivals in Concentrated ($69.3\%$), $64/300$ in Fragmented ($21.3\%$) and $93/300$ in Homogeneous ($31.0\%$).

\begin{table}[t]
\centering
\footnotesize
\setlength{\tabcolsep}{1.5pt}
\renewcommand{\arraystretch}{0.95}
\caption{Baseline comparison, $n = 30$: $\ell_2$ to Shapley at the final step; max stability violation (\% of $v_t(C)$) and consistency violations over the whole horizon. At each arrival the exact separator checks DSFAP's post-QP allocation.
Mean $\pm$ std over ten matched instances; see text. Among the five rules shown, only DSFAP pays a closing subsidy, whose level Section~\ref{sec:market} reports for the unconditioned instances.}
\label{tab:baselines}
\begin{tabular}{llccc}
\toprule
Struct. & Mechanism & $\ell_2$ & maxStab\% & \#Cons. \\
\midrule
Conc. & DSFAP         & $2{,}085 \pm 241$     & $0.00 \pm 0.00$ & $0 \pm 0$    \\
      & Shapley       & $0 \pm 0$             & $1.73 \pm 0.20$ & $74 \pm 7$   \\
      & Fair.\ core   & $7{,}263 \pm 1{,}138$ & $0.75 \pm 0.83$ & $164 \pm 15$ \\
      & CoS           & $7{,}263 \pm 1{,}138$ & $0.00 \pm 0.00$ & $168 \pm 8$ \\
      & Online MC & $17{,}427 \pm 1{,}062$ & $1.46 \pm 0.55$ & $0 \pm 0$ \\
\midrule
Frag. & DSFAP         & $3{,}492 \pm 1{,}091$ & $0.00 \pm 0.00$ & $0 \pm 0$    \\
      & Shapley       & $0 \pm 0$             & $1.61 \pm 0.67$ & $67 \pm 7$   \\
      & Fair.\ core   & $1{,}282 \pm 1{,}204$ & $0.00 \pm 0.00$ & $168 \pm 17$ \\
      & CoS           & $1{,}282 \pm 1{,}204$ & $0.00 \pm 0.00$ & $168 \pm 17$ \\
      & Online MC & $45{,}486 \pm 3{,}162$ & $6.28 \pm 1.44$ & $0 \pm 0$ \\
\midrule
Hom. & DSFAP         & $9{,}218 \pm 1{,}407$     & $0.00 \pm 0.00$ & $0 \pm 0$    \\
      & Shapley       & $0 \pm 0$             & $2.99 \pm 0.63$ & $235 \pm 8$  \\
      & Fair.\ core   & $6{,}690 \pm 3{,}351$ & $2.35 \pm 0.63$ & $224 \pm 11$  \\
      & CoS           & $6{,}690 \pm 3{,}351$ & $0.00 \pm 0.00$ & $225 \pm 13$ \\
      & Online MC & $38{,}323 \pm 2{,}330$ & $6.59 \pm 2.97$ & $0 \pm 0$ \\
\bottomrule
\end{tabular}
\end{table}

\subsection{Sensitivity to Arrival Order} \label{sec:order}

Arrival order is exogenous. On a 30-forwarder instance (4~L/10~M/16~S), the final subsidy runs from $2.65\%$ under \emph{Large-first} to $5.52\%$ under \emph{Small-first}, against $3.12 \pm 0.96\%$ over 20 random orders. Ordering risk, the coefficient of variation of each forwarder's final allocation across orders, is highest for Large ($6.28\%$ vs.\ $2.29\%$ Mid, $1.31\%$ Small). Yet delay pays little: no forwarder lowers its mean cost by more than $1.09\%$ moving from early- to late-arrival positions.

\subsection{Computational Performance and Scalability} \label{sec:scalability}

\begin{figure}[t]
\centering
\begin{subfigure}[b]{1.65in}
\centering
\includegraphics[width=1.65in]{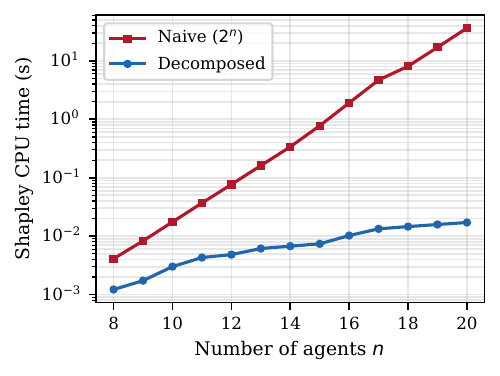}
\subcaption{Exact Shapley vs $2^n$}
\end{subfigure}\hfill
\begin{subfigure}[b]{1.65in}
\centering
\includegraphics[width=1.65in]{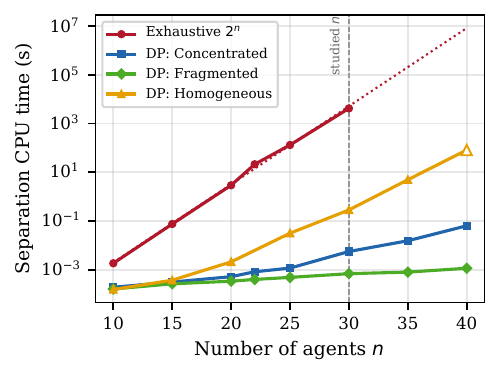}
\subcaption{Separation: DP $2^{w_\pi}$ vs $2^n$}
\end{subfigure}
\caption{Scalability of two major bottlenecks (CPU time):
\textbf{(a) Shapley evaluation} (Proposition~\ref{prop:tl-decomp}): decomposition solves exactly while avoiding $2^n$ blow-up. \textbf{(b) Stability separation}: lane-factor variable elimination (DP, $2^{w_\pi}$) against the exhaustive $2^n$ scan (dotted: fitted trend). 
Optima identical in all paired cases, which use the same prebuilt costs. In (b), exhaustive scans were timed in Concentrated. The hollow Homogeneous point at $n=40$ uses synthetic factors.}
\label{fig:scalability}
\end{figure}

A naive $2^{30}\approx10^9$
coalition scan per step is hopeless at $n = 30$; Section~\ref{sec:scalable}'s accelerations give tractability (Figure~\ref{fig:scalability}).

\paragraph{Decomposed Shapley (Figure~\ref{fig:scalability}a).} The per-lane decomposition matches $2^n$ enumeration while running over $2{,}100\times$ faster at $n = 20$ ($0.017$ vs.\ $36.4$\,s). On \emph{sparse} networks ($L = 10$) runtime grows roughly linearly: $n = 320$ in $0.76$\,s (plus $4.4$\,s to precompute the lane tables). On \emph{dense} networks exact per-lane cost scales as $2^L$, reaching $200$\,s at $L = 18$; a Monte-Carlo estimator (overtaking near $L = 12$) reaches $L = 24$ in $84$\,s.

\paragraph{Stability separation (Figure~\ref{fig:scalability}b).} Lane-factor variable elimination separates in $2^{w_\pi}$ rather than $2^n$ time, up to polynomial factors. At $n = 20$ a separation costs $2.9$\,CPU-s by enumeration in Concentrated and $0.3$--$2.1$\,ms by elimination across structures; at $n = 30$ the corresponding times are $4{,}160$\,CPU-s and $0.7$--$285$\,ms across structures, with min-fill widths $14/9/21$ (Conc./Frag./Hom.); these grow as $\Theta(n)$ (Appendix~\ref{app:sep-cx}).

 End to end, 
six sparse runs at $n=1{,}280$ ($L=10$, width 9) averaged $32.84$ elapsed minutes ($32.77$ CPU-minutes). At $n=300$ ($L=28$, width 27), one random order took $19.31$ elapsed hours. Building the tables used $777.54$ worker CPU-hours in $7.96$ hours on 100 workers, followed by $11.35$ hours on one core for all arrivals. We use $L=28$ to exceed the 27 firms of the largest real collaborative-transport case we know of~\cite{guajardo2018overlapping}. Table~\ref{tab:stage-times} gives the four-stage breakdown. Appendix~\ref{app:timings} reports all 193 runs.

\begin{table}[t]
\centering\footnotesize
\setlength{\tabcolsep}{2pt}

\caption{Mean elapsed time per run. Each row is a market, its $n$ and the time unit. Tables: building the lane cost tables; Shapley, LP/QP and Separation: time in each step over all arrivals; Wall: the whole run. Appendix~\ref{app:timings} reports each run, its CPU time and the time for a separate audit.}
\label{tab:stage-times}
\begin{tabular}{@{}lrrrrrr@{}}
\toprule
Case (unit) & $L$ & Tables & Shapley & LP/QP & Separation & Wall \\
\midrule
Conc. 30 (s) & 15 & 34.64 & 2.50 & 0.09 & 0.24 & 37.47 \\
Frag. 30 (s) & 10 & 0.36 & 0.05 & 0.06 & 0.02 & 0.50 \\
Hom. 30 (min) & 21 & 17.50 & 2.92 & $<0.01$ & 0.03 & 20.45 \\
Sparse 1,280 (min) & 10 & 0.31 & 0.10 & 0.21 & 32.17 & 32.84 \\
Sparse 300 (h) & 28 & 7.96 & 0.03 & $<0.01$ & 11.31 & 19.31 \\
\bottomrule
\end{tabular}
\end{table}

\section{Conclusion}

We introduced the Dynamic Stable and Fair Allocation Problem (DSFAP) for cost-sharing platforms with graphical structure and sequential arrivals. Each agent pays its Shapley cost minus a minimal, agent-level subsidy keeping the allocation core-stable and non-increasing; the two-stage rule (LP, then min-norm QP) is provably stable, consistent, and fair, and consistency turns the core into a basin of attraction for carry-forward allocations under the slack condition. Per-lane decomposition with caching and a variable-elimination oracle make it scale: the $n = 30$ market-structure studies run in seconds on average in the two 15-lane markets and in about $20$ minutes in the three-lane market. For the freight forwarding use case, only DSFAP enforces all three jointly against sequential-Shapley, fairest-core, cost-of-stability, and online marginal-cost baselines; closing subsidies stay modest (highest mean $7.16\%$ in Homogeneous, peak about $8.2\%$ of coalition cost across the 30 unconditioned instances), and large forwarders bear the most ordering risk. Open directions include \textit{departures}, the single-large-lane regime, misreporting of requests or capacity, false-name participation, and an I4EA guarantee for strategic arrival timing alongside core stability.

\section*{Acknowledgments}
Shih-Fen Cheng acknowledges support from Singapore Management University through its Urban Institute Seed Grant (Project Number: 2026-UI-002).

\label{end:conferencebody}

\bibliography{ref_v3}

\makeatletter
\par\addpenalty{-300}\addvspace{3ex plus 1ex}
{\centering\noindent\LARGE\bf Appendix\par}
\nobreak\vspace{1ex}\@afterheading
\makeatother
\appendix
\numberwithin{equation}{section}
\numberwithin{table}{section}
\section{Detailed Proofs}
\label{app:proofs}

We give the full feasibility and symmetry arguments for the rule and count the operations needed to compute Shapley values.

\paragraph{Proposition~\ref{prop:stable-consistent} (Stability and consistency).}
Let $\mathbf{e}(t)$ be returned by the two-stage rule and $\mathbf{x}(t) = \boldsymbol{\phi}(t) - \mathbf{e}(t)$. Then at every $t$: (a)~$\sum_{i \in C} x_i(t) \le v_t(C)$ for every $C \subseteq N_t$, so $\mathbf{x}(t)$ is stable under the external subsidy $E^* = v_t(N_t) - \sum_i x_i(t) \ge 0$~\cite{bachrach2009cost}; and (b)~$x_i(t) \le x_i(t-1)$ for every incumbent $i \in N_{t-1}$.

\begin{proof}
The rule returns a point feasible for the subsidy
LP~\eqref{eq:abs_obj}--\eqref{eq:abs_nonneg}, since stage two minimizes
$\sum_i e_i(t)^2$ over the face $\{\sum_i e_i(t) = E^*\}$ of LP optima, which
lies inside the LP feasible set. (That set is non-empty, since taking every $e_i(t)$
large enough satisfies all lower-bound
constraints~\eqref{eq:abs_stability}--\eqref{eq:abs_nonneg}, and the objective is
bounded below by $0$, so $E^*$ is attained; the face is then non-empty and
compact, and strict convexity makes the stage-two optimum unique.) For~(a),
every proper coalition $C \subset N_t$ obeys~\eqref{eq:abs_stability}, hence
$\sum_{i \in C} x_i(t) = \sum_{i \in C}\phi_i(t) - \sum_{i \in C} e_i(t) \le
v_t(C)$; for $C = N_t$, Shapley efficiency gives $\sum_{i}\phi_i(t) = v_t(N_t)$,
so $\sum_{i} x_i(t) = v_t(N_t) - E^* \le v_t(N_t)$, the deficit being exactly the
non-negative total subsidy $E^*$. For~(b), constraint~\eqref{eq:abs_consistency}
gives $e_i(t) \ge \phi_i(t) - x_i(t-1)$ for each $i \in N_{t-1}$, whence
$x_i(t) = \phi_i(t) - e_i(t) \le x_i(t-1)$.
\end{proof}

\paragraph{Proposition~\ref{prop:fairness} (Fairness axioms).}
At every $t$: (a) \emph{Equal treatment of equals.} If $i, j$ are symmetric in $v_t$ and either both are newly arrived or $x_i(t-1) = x_j(t-1)$, then $x_i(t) = x_j(t)$. (b) \emph{Null player.} If $i$ is a null player in $v_t$ and either is newly arrived or $x_i(t-1) \ge 0$, then $e_i(t) = 0$ and $x_i(t) = 0$.

\begin{proof}
\emph{(a)} Symmetry implies $\phi_i(t) = \phi_j(t)$. Let $\sigma$ be the
transposition that swaps $i$ and $j$ and fixes all other agents. Because $v_t$ is
symmetric in $i$ and $j$, every stability constraint maps to another under
$\sigma$, so the stability set is $\sigma$-invariant; the consistency bounds are
$\sigma$-invariant because $\phi_i(t) = \phi_j(t)$ and, by hypothesis, the
previous allocations of $i$ and $j$ are both absent or equal; and the objectives
$\sum_k e_k$ and $\sum_k e_k^2$ are symmetric. Hence $\sigma$ maps the feasible
set of each stage onto itself while preserving the objective. Let $\mathbf{e}^*$
be the stage-two optimum, unique by strict convexity. Then $\sigma(\mathbf{e}^*)$
is also feasible and optimal, so $\sigma(\mathbf{e}^*) = \mathbf{e}^*$; that is,
$e_i^*(t) = e_j^*(t)$, and $x_i(t) = \phi_i(t) - e_i(t) = \phi_j(t) - e_j(t) =
x_j(t)$.

\emph{(b)} The null-player axiom gives $\phi_i(t) = 0$. Take any stage-one
feasible $\mathbf{e}$ with $e_i > 0$ and define $\mathbf{e}'$ equal to
$\mathbf{e}$ except $e_i' = 0$; non-negativity still holds. The consistency bound
for $i$ reads $e_i \ge \phi_i(t) - x_i(t-1) = -x_i(t-1) \le 0$ (and is absent if
$i$ is new), so $e_i' = 0$ satisfies it. For any coalition $C \ni i$ with
$C \subset N_t$, nullity gives $v_t(C) = v_t(C \setminus \{i\})$ and
$\sum_{k \in C}\phi_k(t) = \sum_{k \in C \setminus \{i\}}\phi_k(t)$, so the
stability constraint for $C$ is implied by the constraint for $C \setminus \{i\}$
together with $e_i \ge 0$; it therefore holds at $\mathbf{e}'$. Thus
$\mathbf{e}'$ is feasible with strictly smaller total subsidy, so no stage-one
optimum has $e_i > 0$. Consequently the minimum-subsidy face, and in particular
the stage-two optimum, has $e_i(t) = 0$, giving $x_i(t) = \phi_i(t) = 0$.
\end{proof}

\paragraph{Proposition~\ref{prop:tl-decomp} (Tradelane decomposition).}
If $v(\tilde{F}) = \sum_{\ell} v_\ell(\tilde{F} \cap F_\ell)$, then for every forwarder $i$, $\phi_i(v) = \sum_{\ell:\, i \in F_\ell} \phi_i(F_\ell, v_\ell)$, where $\phi_i(F_\ell, v_\ell)$ is the Shapley value of $i$ in the game restricted to $F_\ell$. Consequently all Shapley values can be computed in $O(m\,L\,2^{L})$ time with constant-time lookups in prebuilt lane tables, where $m$ is the number of lanes and $L = \max_\ell |F_\ell|$.

\begin{proof}
Lift each per-tradelane game $v_\ell$ to the full set $N$ by treating forwarders
outside $F_\ell$ as null players; removing null players leaves the Shapley values
of the rest unchanged. By additivity of the Shapley operator applied to
$v = \sum_\ell v_\ell$, $\phi_i(v) = \sum_\ell \phi_i(v_\ell)$, and each term
equals $\phi_i(F_\ell, v_\ell)$ when $i \in F_\ell$ and is zero otherwise. For
the complexity, computing all $|F_\ell|$ Shapley values on lane $\ell$ evaluates
marginal contributions over the $2^{|F_\ell|}$ sub-coalitions of $F_\ell$, costing
$O(|F_\ell|\,2^{|F_\ell|})$; summing over the $m$ lanes and bounding
$|F_\ell| \le L$ gives $O(m\,L\,2^{L})$.
\end{proof}

The main text's second acceleration is the incremental reuse across arrivals of
the cached size-$k$ marginal sums
$Z(N,k,i) = \sum_{|C| = k,\, C \subseteq N \setminus \{i\}}
[\,v(C \cup \{i\}) - v(C)\,]$, the quantities that the Shapley
formula~\eqref{eq:shapley} weights and adds up.

\begin{lemma}[Incremental caching speedup] \label{lem:caching}
Recomputing all Shapley values from scratch at a step with $n$ agents evaluates
$n\,2^{n-1}$ marginal contributions; the incremental update of the cached
$Z(N,k,i)$ evaluates $(n{+}1)\,2^{n-2}$. The ratio is
$\tfrac{n\,2^{n-1}}{(n+1)\,2^{n-2}} = \tfrac{2n}{n+1}$, which increases in $n$
and approaches $2$ from below.
\end{lemma}

\begin{proof}
From scratch, each of the $n$ agents requires the marginal contribution of every
one of the $2^{n-1}$ subsets of the other agents, giving $n\,2^{n-1}$.
Incrementally, write $N_t = N_{t-1}\cup\{f_t\}$ with $|N_t| = n$. An incumbent
$i \in N_{t-1}$ holds $Z(N_{t-1},k,i)$, which aggregates exactly the coalitions
$C \subseteq N_{t-1}\setminus\{i\}$, and these marginals are unchanged at step
$t$ by persistence (Assumption~\ref{ass:persistence}); the coalitions
$C \subseteq N_t\setminus\{i\}$ not yet covered are those containing $f_t$, of
which there are $2^{n-2}$. Because the size-$k$ grouping factors the
combinatorial weight out of $Z$, the cached sums remain reusable even though the
weights themselves change with $n$. Initializing the newcomer costs $2^{n-1}$.
Summing over the $n-1$ incumbents gives
$(n-1)\,2^{n-2} + 2^{n-1} = (n{+}1)\,2^{n-2}$.
\end{proof}

The ratio counts marginal-contribution evaluations only, so measured
runtime speedups fall below it (the $1.58\times$ reported in the main text
against a count ratio of $40/21 = 1.90$ at $n = 20$): cache maintenance and
per-lane cost lookups are not themselves evaluations.

\section{Separating Core-Stability Constraints by Variable Elimination}
\label{app:separation}

The constraint-generation loop of Section~\ref{sec:scalable} terminates and is
correct: every iteration that does not stop adds a constraint the current point
violates and that the working set $\mathcal{C}$ does not already hold, so no
constraint is added twice and, the family being finite, the loop halts. At
termination the oracle reports no violation, so the final point satisfies every
stability constraint while optimizing a relaxation of the full LP; it is
therefore feasible \emph{and} optimal for that LP. Returning the \emph{most}
violated cut is a convergence heuristic, not a correctness requirement: any
violated cut suffices. Stage two runs the same loop again on the quadratic
program~\eqref{eq:qp_obj}--\eqref{eq:qp_budget}, warm-started from the cuts stage
one generated; the argument just given applies unchanged, so that loop halts too
and returns the true quadratic optimum. It cannot simply inherit those cuts: an
oracle certifies the point it was given, so clearing stage one's optimum says
nothing about the rest of the minimum-subsidy face, and the quadratic stage may
move to a point there that violates a coalition no earlier cut had reason to
exclude.

All the difficulty concentrates in the separation routine, which the rest of this
section makes tractable: Section~\ref{app:sep-map} writes it as a maximization of
a sum of local terms, Section~\ref{app:sep-ve} solves that exactly by variable
elimination, and Section~\ref{app:sep-cx} bounds the cost by the network
treewidth and reports the elimination orders and widths the implementation
actually pays.

\paragraph{What is standard here, and what is not.}
Two of those three steps are textbook. Section~\ref{app:sep-ve} is bucket
elimination~\cite{zhang1994simple,dechter1999bucket} run on the max-sum
semiring, and Proposition~\ref{prop:separation} is its induced-width
guarantee~\cite{koller2009probabilistic}; we restate both only far enough to fix
notation and to name the width the implementation actually pays. The
contribution is the reduction of Section~\ref{app:sep-map}: separating a
core-stability constraint \emph{is} a MAP query on the tradelane factor graph, so
a certificate that classically costs a $2^n$ scan inherits that guarantee
exactly. Compact representations of coalitional games whose induced hypergraph
governs complexity are themselves familiar~\cite{ieong2005marginal,greco2009complexity}.
What is specific here is narrower. The freight cost game already decomposes by
lane, that decomposition is precisely the factorization elimination consumes, and
the treewidth of the resulting graph is therefore what prices row generation for
the core. Its two consequences, the lane-clique bound $\mathrm{tw} \ge L-1$ with
its tightness condition and the measured widths of Table~\ref{tab:tw}, are ours.

\subsection{Separation as Maximizing a Sum of Local Terms}
\label{app:sep-map}

Fix the current allocation $x_i = \phi_i - e_i$. By the subsidy form of
stability~\eqref{eq:abs_stability}, a coalition $C$ is violated exactly when
$\sum_{i \in C} x_i - v(C) > 0$, so the separation oracle, lines~7 and 13 of the main
text's Algorithm~\ref{alg:mechanism}, must compute
\begin{equation}
\nu = \max_{C \subseteq N} \ f(C), \qquad
f(C) = \sum_{i \in C} x_i - v(C),
\label{eq:sep-obj}
\end{equation}
and return an attaining $C$. The empty and full coalitions are harmless:
$f(\emptyset)=0$, and Shapley efficiency makes $f(N) = -\sum_i e_i \le 0$ at
every point the loop visits, since subsidies are non-negative. So whenever
$\nu > 0$ the maximizer is automatically a \emph{proper} coalition, the only kind
that yields a usable cut. Searching all $2^n$ subsets directly is the bottleneck
we avoid.

Encode a coalition by its indicator vector $z \in \{0,1\}^n$, with $z_i = 1$ iff
$i \in C$, and expand $v$ by the per-tradelane decomposition
$v(C) = \sum_{\ell} v_\ell(C \cap F_\ell)$ of Section~\ref{sec:costgame}
(Eq.~\eqref{eq:tl-cost}, $m$ lanes $F_1,\dots,F_m$). The
objective~\eqref{eq:sep-obj} becomes the main text's separation
objective~\eqref{eq:sep}, a sum of \emph{local terms} of $z$:
\begin{equation}
\begin{aligned}
f(z) &= \underbrace{\sum_{i \in N} x_i\,z_i}_{\text{$n$ unary terms}}
\;+\; \underbrace{\sum_{\ell=1}^{m} \psi_\ell\!\big(z_{F_\ell}\big)}_{\text{$m$ lane terms}}, \\
&\text{where }\ \psi_\ell(z_{F_\ell}) = -\,v_\ell\big(\{i \in F_\ell : z_i = 1\}\big),
\end{aligned}
\label{eq:sep-factored}
\end{equation}
where $z_{F_\ell}$ is the sub-vector of $z$ on lane $F_\ell$.

Each summand of~\eqref{eq:sep-factored} is a \emph{factor}: a function that reads
only a few of the $n$ coordinates of $z$, the set it reads being its
\emph{scope}, and that is stored as a lookup table with one row per $0/1$
assignment of that scope. Index the $n+m$ factors uniformly by $a$. For an agent
$a=i$, the \emph{unary factor} $\psi_a = u_i$ with $u_i(z_i) = x_i z_i$ has
scope $S_a = \{i\}$ and two rows; for a lane $a = \ell$, the \emph{lane factor}
$\psi_a = \psi_\ell$ has scope $S_a = F_\ell$ and $2^{|F_\ell|}$ rows listing
$-v_\ell(S)$ for every subset $S$ of that lane's forwarders. With this
convention $f(z) = \sum_a \psi_a(z_{S_a})$, and nothing has been approximated:
the single table of $2^n$ rows that would list $f$ on every coalition has been
replaced by $n+m$ small tables, the largest with $2^L$ rows,
$L = \max_\ell |F_\ell|$. Variable elimination maximizes such a sum without ever
rebuilding the big table.

\subsection{Variable Elimination}
\label{app:sep-ve}

Variable elimination~\cite{zhang1994simple,dechter1999bucket} rests on a single
identity: a maximization slides past any term that does not mention the variable
being maximized, so $\max_{z_k}\big[\,g + h(z_k)\,\big] = g + \max_{z_k} h(z_k)$
whenever $g$ is free of $z_k$. Maximizing $f(z) = \sum_a \psi_a$ over $z_k$
therefore touches only the factors whose scope contains $k$; the rest pass
outside the $\max$ unchanged. Agents can thus be removed one at a time.

\paragraph{One elimination step.}
Fix an \emph{elimination order} $\pi$, a permutation of $N$, and maintain a
working set of factors, initially the $n+m$ factors of~\eqref{eq:sep-factored}.
Eliminating the next agent $k$ takes four moves. \emph{Bucket:} collect $B_k$, the
factors in the working set whose scope contains $k$, and remove them from it;
write $U_k$ for the union of their scopes. \emph{Combine:} add them pointwise
into one factor $\Psi_k = \sum_{\psi \in B_k} \psi$ of scope $U_k$, a table of
$2^{|U_k|}$ rows. \emph{Maximize out:} for each assignment of the remaining
agents $R_k := U_k \setminus \{k\}$, keep the better of $z_k = 0$ and $z_k = 1$,
collapsing the $k$ axis into a \emph{new factor}
$\lambda_k(z_{R_k}) = \max_{z_k} \Psi_k$ of scope $R_k$ and $2^{|R_k|}$ rows,
and record alongside it $\delta_k(z_{R_k})$, the value of $z_k$ that attained
each of those maxima. \emph{Insert:} put $\lambda_k$ into the working set, where
it stands in for the whole bucket $B_k$, and the next elimination treats it
exactly like an original factor. These four moves are one step of bucket
elimination~\cite{dechter1999bucket,koller2009probabilistic}, specialized to the
max-sum semiring and to the factors of~\eqref{eq:sep-factored}.

After all $n$ agents are eliminated every surviving factor has empty scope, so
the working set is a set of constants whose sum is $\nu = \max_z f(z)$. A
maximizing coalition is then recovered by \emph{back-substitution}, replaying
the records in reverse: $\delta_k$ is indexed only by agents eliminated
\emph{after} $k$, so by the time $\delta_k$ is read those agents already carry
values and $z_k := \delta_k(z_{R_k})$ is determined. Returning
$\big(\nu,\, C = \{i : z_i = 1\}\big)$ answers the separation query.

\paragraph{Correctness.}
The identity above gives this by induction along the elimination
order: when $k$ is removed, it appears only in the factors of $B_k$, so replacing
$B_k$ by $\max_{z_k}\sum_{\psi \in B_k}\psi$ leaves $\max_z f$ unchanged; after
$n$ steps the surviving constants sum to the global maximum, and the recorded
argmaxes reconstruct a maximizer.

\subsection{Complexity: the $2^{\mathrm{tw}}$ Bound}
\label{app:sep-cx}

The cost of variable elimination is dominated by the size of the largest factor
table it builds, governed by a purely structural quantity, the treewidth.

\setcounter{definition}{2}
\begin{definition}[Co-occurrence graph, induced width, treewidth]
The \emph{agent co-occurrence graph} $G=(N,E)$ has an edge $\{i,j\}$ whenever $i$
and $j$ lie in a common factor scope. Run the elimination symbolically along an
order $\pi$, tracking only scopes: eliminating $k$ creates the factor
$\lambda_k$ with scope $R_k := U_k \setminus \{k\}$ and adds the \emph{fill-in}
edges that make $R_k$ a clique. The \emph{width} of $\pi$ is
$w_\pi = \max_{k} |R_k|$, and the \emph{treewidth} is
$\mathrm{tw} = \min_\pi w_\pi$, the width of the best order.
\end{definition}

These are the standard notions~\cite{koller2009probabilistic}, stated
operationally because that is what the algorithm computes; treewidth so defined
coincides with the tree-decomposition one. What the freight structure adds is the
shape of $G$. In~\eqref{eq:sep-factored} the unary terms add no edges, so two
agents are adjacent iff they share a lane: each lane $F_\ell$ is a clique, and
$G$ is exactly their union.

\paragraph{Proposition~\ref{prop:separation} (Separation complexity).}
Along any elimination order $\pi$ no table exceeds $2^{w_\pi+1}$ entries, where the \emph{induced width} $w_\pi = \max_k |R_k|$ is the largest reduced scope elimination leaves behind. Variable elimination therefore solves~\eqref{eq:sep} exactly in $O((n+m)\,2^{w_\pi+1})$ time and space, and over the best order in $O((n+m)\,2^{\mathrm{tw}})$, where $\mathrm{tw} = \min_\pi w_\pi$ is the treewidth of the agent co-occurrence graph. These bounds assume constant-time lookups in prebuilt lane tables.

The induced-width guarantee for bucket elimination~\cite{dechter1999bucket} follows here by counting the factors in~\eqref{eq:sep-factored}.

\begin{proof}
Exactness is the correctness argument of Section~\ref{app:sep-ve}. For the cost,
place each factor in the bucket of the agent of its scope that is \emph{earliest}
in $\pi$, which is consistent with the elimination step above. A standard
induction along $\pi$ shows that any factor placed in $k$'s bucket has every one
of its other agents adjacent to $k$ in the induced graph and eliminated
\emph{after} $k$: the original factors are cliques of $G$, and the invariant
survives each step because $\lambda_k$ has scope $R_k$, which the fill-in edges
turn into a clique. Hence
$|U_k| = |R_k|+1 \le w_\pi+1$ and no table exceeds $2^{w_\pi+1}$ entries.
Eliminating $k$ then costs $|B_k|-1$ pointwise additions and one maximizing pass
over such a table. Each factor lives in exactly one bucket, and the factors are
the $n$ unary and $m$ lane originals plus at most one new factor per elimination,
so $\sum_k |B_k| \le 2n+m$ and the total time is
$O\big((n+m)\,2^{w_\pi+1}\big)$. Space is bounded by the largest stored table,
$O(2^{w_\pi+1})$, plus the argmax records. Taking the minimizing order makes
$w_\pi=\mathrm{tw}$.
\end{proof}

\setcounter{remark}{0}
\begin{table}[t]
\centering \small
\caption{Measured final-step min-fill induced width $w_\pi$ (the quantity the oracle
actually pays, and an upper bound on the treewidth $\mathrm{tw}$) against
busiest-lane occupancy $L=\max_\ell|F_\ell|$, by experimental family. Lane
membership is fixed by the structure, so the widths are seed-independent;
Remark~\ref{rem:widths} reads off how tight they are.}
\label{tab:tw}
\begin{tabular}{lccc}
\toprule
Family & $n$ & $L$ & $w_\pi$ \\
\midrule
Concentrated (15 lanes) & 30 & 15 & 14 \\
                        & 40 & 17 & 17 \\
Fragmented (15 lanes)   & 30 & 10 & 9  \\
                        & 40 & 12 & 11 \\
Homogeneous (3 lanes)    & 30 & 21 & 21 \\
                        & 40 & 28 & 29 \\
\midrule
Sparse gen.\ ($L\!\le\!10$)  & 40  & 10 & 9 \\
                             & 160 & 10 & 9 \\
                             & 320 & 10 & 9 \\
                             & $1{,}280$ & 10 & 9 \\
Sparse gen.\ ($L\!\le\!28$) & 100 & 28 & 27 \\
                             & 300 & 28 & 27 \\
Dense gen.\ (4 lanes)         & 40 & 20 & 29 \\
                             & 60 & 30 & 44 \\
\bottomrule
\end{tabular}
\end{table}
\begin{remark}[Elimination order and measured widths]
\label{rem:widths}
Finding an order of minimum width is NP-hard~\cite{arnborg1987complexity}, so
the implementation does not compute $\mathrm{tw}$: it uses the standard
\emph{min-fill} heuristic of \citeauthor{kjaerulff1990triangulation}
\shortcite{kjaerulff1990triangulation}, eliminating next the vertex whose removal
adds the fewest fill-in edges, and reports that order's
induced width $w_\pi\ge\mathrm{tw}$. Any order is correct
(Proposition~\ref{prop:separation}); the order determines the width in the exponent. The agent co-occurrence graph is a union of tradelane cliques, so
$\mathrm{tw} \ge \max_\ell |F_\ell| - 1$, and this lower bound is met whenever
the lanes overlap acyclically, each new lane sharing agents with at most one
established cluster so that the lanes admit a junction tree.

Table~\ref{tab:tw} shows how close min-fill comes to it. For Fragmented and
the sparse generator $w_\pi = L-1$ attains the bound, so there $w_\pi$ is the
treewidth exactly; Concentrated is near-tight, at $w_\pi \in \{L-1, L\}$. The
interlocking-hub families, Homogeneous and the dense generator, instead have
$w_\pi \ge L$: their lanes overlap cyclically, the junction-tree case does not
apply, and $w_\pi$ is an upper bound whose gap to $\mathrm{tw}$ we do not
resolve. The growth the main text quotes is read off the same table: in each
fixed-lane family $w_\pi$ stays a roughly constant fraction of $n$ across both
sizes tabulated, so $w_\pi = \Theta(n)$, that fraction at $n = 30$ being $0.47$
(Concentrated), $0.30$ (Fragmented) and $0.70$ (Homogeneous). The
bounded-occupancy sparse generator with $L=10$ has $w_\pi = 9$ at tested sizes from $n = 20$ through $n = 1{,}280$.
\end{remark}

\section{A Core Basin of Attraction}
\label{app:dynamics}
\label{app:basin}

This section proves Theorem~\ref{thm:basin-main} and Corollaries~\ref{cor:subsidy-growth-main} and~\ref{cor:invariance-main} of the main text. Throughout,
$N_{t-1}$ is the incumbent set, $f_t$ the
agent arriving at step $t$, and $N_t=N_{t-1}\cup\{f_t\}$; we use persistence
(Assumption~\ref{ass:persistence}): $v_t(C)=v_{t-1}(C)$ for every
$C\subseteq N_{t-1}$. An allocation is \emph{stable} if $\sum_{i\in C}x_i\le v(C)$
for all $C$; the mechanism returns such an $\mathbf{x}(t)$ at every step
(Proposition~\ref{prop:stable-consistent}).

Fix a step at which $\mathbf{x}(t-1)$ is stable for $v_{t-1}$. Write the newcomer's
\emph{marginal cost} against $A\subseteq N_{t-1}$ as
$\mu(A)=v_t(A\cup\{f_t\})-v_t(A)$, and the \emph{core slack} of a coalition as
$\sigma(C)=v_{t-1}(C)-\sum_{i\in C}x_i(t-1)\ge 0$. The \emph{carry-forward
allocation} $\mathbf{y}$ on $N_t$ leaves incumbents untouched and lets the newcomer absorb
the change in total cost, $y_i=x_i(t-1)$ for $i\in N_{t-1}$ and
$y_{f_t}=\mu(N_{t-1})=v_t(N_t)-v_t(N_{t-1})$. Thus the carry-forward preserves the previous shortfall. For the rule's allocation,
$\sum_{i\in N_t}y_i=v_t(N_t)-E^*(t-1)$, so efficiency holds exactly when $E^*(t-1)=0$.

\begin{lemma}[Carry-forward stability gaps]
\label{lem:cf-gap}
For every coalition $C\subseteq N_t$, writing $C'=C\setminus\{f_t\}\subseteq N_{t-1}$,
\[
\sum_{i\in C}y_i-v_t(C)=
\begin{cases}
-\,\sigma(C), & f_t\notin C,\\[3pt]
\mu(N_{t-1})-\mu(C')-\sigma(C'), & f_t\in C.
\end{cases}
\]
\end{lemma}

\begin{proof}
If $C\subseteq N_{t-1}$ then $\sum_C y_i=\sum_C x_i(t-1)$ and $v_t(C)=v_{t-1}(C)$
by persistence, giving $-\sigma(C)$. If $C=C'\cup\{f_t\}$ then
$\sum_C y_i=\sum_{C'}x_i(t-1)+\mu(N_{t-1})$ and, by persistence,
$v_t(C)=v_{t-1}(C')+\mu(C')$; subtracting yields
$[\mu(N_{t-1})-\mu(C')]-\sigma(C')$.
\end{proof}

\paragraph{Theorem~\ref{thm:basin-main} (Core basin of attraction).}
Suppose persistence (Assumption~\ref{ass:persistence}) holds and $\mathbf{x}(t-1)$ is stable for $v_{t-1}$. If every coalition $C \subseteq N_{t-1}$ has enough slack to absorb the increase in the newcomer's marginal cost, $\mu(N_{t-1}) - \mu(C) \le \sigma(C)$, then carrying $\mathbf{x}(t-1)$ forward (incumbents unchanged, $f_t$ charged $\mu(N_{t-1})$) yields an allocation satisfying every core inequality of $v_t$, i.e., stable for $v_t$.

For reference, the slack condition at this arrival is
\begin{equation}
\mu(N_{t-1})-\mu(C)\;\le\;\sigma(C)\qquad\text{for all }C\subseteq N_{t-1}.
\tag{$\star$}\label{eq:basin}
\end{equation}

\begin{proof}
By Lemma~\ref{lem:cf-gap}, every incumbent coalition $C\subseteq N_{t-1}$ has
carry-forward gap $\sum_{i\in C}y_i-v_t(C)=-\sigma(C)\le 0$ (using only
$\sigma(C)\ge 0$, i.e.\ stability of $\mathbf{x}(t-1)$), so it is satisfied. A coalition
$C\cup\{f_t\}$ with $C\subseteq N_{t-1}$ has gap
$[\mu(N_{t-1})-\mu(C)]-\sigma(C)$, which is $\le 0$ exactly
when~\eqref{eq:basin} holds at $C$; under the hypothesis it holds for every
$C\subseteq N_{t-1}$. Hence $\mathbf{y}$ satisfies every core inequality of $v_t$.
\end{proof}

The proof uses
only $\sigma(C)\ge 0$, never efficiency of $\mathbf{x}(t-1)$, so it applies verbatim to
the mechanism's own (sub-efficient) allocations.

Condition~\eqref{eq:basin} reads: the newcomer's marginal-cost \emph{bulge}, how
much more it costs against the whole incumbent set than against a sub-coalition
$C$, must fit inside that sub-coalition's slack $\sigma(C)$, which consistency
preserves for incumbent coalitions.

\paragraph{Corollary~\ref{cor:subsidy-growth-main} (Subsidy growth at an arrival).}
Under the hypotheses of Theorem~\ref{thm:basin-main}, let $\mathbf{y}$ be the carry-forward of the rule's previous allocation, and let $D_t=\sum_{i\in N_t}\max\{y_i-\phi_i(t),0\}$ be its total excess above the new Shapley caps. Then $E^*(t)\le E^*(t-1)+D_t$. When $D_t=0$, the subsidy cannot rise.

\begin{proof}
Clip each charge at its new cap, setting $z_i=\min\{y_i,\phi_i(t)\}$.
Theorem~\ref{thm:basin-main} gives $\sum_{i\in C}y_i\le v_t(C)$ for every coalition $C$.
Lowering charges preserves all these inequalities. Each incumbent also has
$z_i\le y_i=x_i(t-1)$, and each subsidy $\phi_i(t)-z_i$ is non-negative.
Thus $\mathbf{z}$ is feasible for stage one. Shapley efficiency gives
$\sum_i\phi_i(t)=v_t(N_t)$, and the carry-forward preserves the previous shortfall,
so $\sum_i(\phi_i(t)-y_i)=E^*(t-1)$. Clipping lowers total charges by
$\sum_i(y_i-z_i)=D_t$. The subsidy of this feasible allocation is therefore
$E^*(t-1)+D_t$, which bounds the minimum.
\end{proof}

The allocation $\mathbf{y}$ witnesses stability, but it need not be feasible for the DSFAP. Under the slack condition~\eqref{eq:basin}, its subsidies $\phi_i(t)-y_i$ satisfy the stability constraints~\eqref{eq:abs_stability} by Theorem~\ref{thm:basin-main} and the consistency constraints~\eqref{eq:abs_consistency} with equality. They violate the cap~\eqref{eq:abs_nonneg} for every agent with $y_i>\phi_i(t)$, as happens when an arrival lowers an incumbent's Shapley cost below its standing charge. So $\mathbf{y}$ is feasible exactly when $D_t=0$. The rule
minimizes total subsidy and may charge the newcomer differently. Consistency alone already confines
separation to coalitions containing $f_t$, since every trial allocation $\mathbf{x}(t)$ satisfying the consistency constraints has
$\sum_{i\in C}x_i(t)\le\sum_{i\in C}x_i(t-1)\le v_{t-1}(C)=v_t(C)$ for every
incumbent coalition $C\subseteq N_{t-1}$. Even when $D_t=0$ and $\mathbf{y}$ meets every Shapley cap, the rule may select
a different allocation. Its LP or QP can encounter violated newcomer coalitions during reoptimization.

On one lane with capacity-$30$ containers at unit cost, suppose three forwarders
arrive with one shipment each, of sizes $18$, $18$ and $12$ in that order.
The first two each pay $1$ and $E^*(2)=0$. The third shipment fits beside
either incumbent. The slack condition~\eqref{eq:basin} holds, and the
carry-forward $\mathbf{y}=(1,1,0)$ is stable. The Shapley vector is
$(5/6,5/6,1/3)$, giving $D_3=1/3$. Both incumbents' Shapley costs fall below their standing charge of $1$, so $\mathbf{y}$ violates the cap~\eqref{eq:abs_nonneg} and is infeasible for the DSFAP. Each pair containing the newcomer
costs $1$. Separation adds both pair constraints. The exact optimum is
$(5/6,5/6,1/6)$, so the actual subsidy increase is $E^*(3)-E^*(2)=1/6$.

\paragraph{Corollary~\ref{cor:invariance-main} (Forward invariance).}
Start from $\mathbf{x}(t_0-1)\in\mathrm{Core}(v_{t_0-1})$. Suppose persistence and the slack condition of Theorem~\ref{thm:basin-main} hold at every arrival $\tau\ge t_0$, with slack evaluated at the preceding carry-forward allocation. Then each carry-forward allocation lies in $\mathrm{Core}(v_\tau)$.

\begin{proof}
Carry the initial core allocation forward through the arrival sequence. Its shortfall starts at zero and stays there because each entrant pays the change in total cost. At each step, evaluate~\eqref{eq:basin} using the preceding carry-forward charges. Whenever those charges are stable and the condition holds, Theorem~\ref{thm:basin-main} gives stability at the next step. Induction yields both efficiency and stability throughout.
\end{proof}

\paragraph{From the carry-forward to the rule.}
By Corollary~\ref{cor:invariance-main} the carry-forward path stays in the core, and its incumbents' charges never change. It therefore meets the stability and consistency constraints at every arrival with zero subsidy. Now let the initial core allocation be the rule's own, so that $E^*(t_0-1)=0$, and suppose $D_\tau=0$ at an arrival $\tau$ whose preceding carry-forward allocation is also the rule's. Corollary~\ref{cor:subsidy-growth-main} gives $E^*(\tau)\le 0$, hence $\mathbf{e}(\tau)=\mathbf{0}$ and $\mathbf{x}(\tau)=\boldsymbol{\phi}(\tau)$. The carry-forward has zero shortfall and no charge above its cap, so it also equals $\boldsymbol{\phi}(\tau)$, and the argument repeats at the next arrival. While the slack condition holds, the rule therefore pays no subsidy until some carried charge exceeds its new Shapley cap, as at the third arrival in the example above.

\section{How Far Is the FFD Game from the Exact Game?}
\label{app:ffd}

The main experiments price coalitions with first-fit decreasing (FFD). If an allocation $x$ is stable for those prices, then $x(C)-v_{\rm exact}(C)\le v_{\rm FFD}(C)-v_{\rm exact}(C)$ for each coalition $C$, where $x(C)=\sum_{i\in C}x_i$. We first measure the cost difference, then test the charges against exact packing costs.

The approximation is confined to a single integer. On lane $\ell$ a coalition
pays for the $n^*_\ell$ cheapest containers its members pool, and FFD and exact
bin packing differ only in $n^*_\ell$; the container prices are the same. We
compared FFD with exact arc-flow bin packing in $317{,}600$ lane-packing evaluations. We enumerated every lane subset in ten Fragmented and three Concentrated instances, with about $28$ times as many subsets per Concentrated instance. In ten Homogeneous instances, each with three lanes of $18$--$21$ forwarders, we drew $3{,}000$ subsets per lane. For each of the 13 exhaustively tabulated instances, we compare the two costs for $20{,}000$ coalitions, including all singletons, all
prefixes of the arrival order, and the grand coalition.

\paragraph{Results.} FFD returns the optimal bin count on $92.8\%$ of the
audited lane subsets and is never more than two bins over. Propagated to
coalitions, the cost overestimate averages $0.06\%$ ($0.03$--$0.11\%$ across
instances) and reaches $0.23\%$ on the grand coalition. The worst case is far larger but also
far more local: a \emph{single forwarder's standalone cost} is overestimated by
up to $10.6\%$, because one surplus container is a large share of a small total,
and among sampled coalitions with at least five members, the largest cost overestimate was $2.04\%$. Shapley values,
computable exactly wherever the enumeration is exhaustive, had a maximum absolute relative difference of $3.14\%$ across agents. No subadditivity violation appeared in any of the
$3{,}000$ disjoint coalition pairs sampled per instance.

\paragraph{Allocation overcharge.}
For seeds 42--51 in each of Concentrated and Fragmented ($n=30$), we built exact tables for every lane subset. At each of the 600 arrivals we held the original FFD charges $x$ fixed and maximized $100[x(C)/v_{\rm exact}(C)-1]$ over all non-empty coalitions of active forwarders. At a candidate ratio $r$, variable elimination maximizes $x(C)-r v_{\rm exact}(C)$. A positive maximum supplies a coalition with a larger ratio. Repeating until the residual vanishes to numerical tolerance gives the worst relative overcharge. It reached $0.42854\%$ in Concentrated and $0.56007\%$ in Fragmented. No singleton paid above its own exact cost in either structure. Table~\ref{tab:baselines} uses a different statistic. At each arrival it divides the largest overcharge in currency units by that coalition's FFD cost, then takes the largest such percentage over the instance.

\paragraph{Paired exact-cost rerun.}
On the same 20 instances and arrival orders, we recomputed all Shapley values and reran both optimization stages with exact costs. All 600 allocations satisfied every coalition inequality to numerical tolerance, and no incumbent charge increased beyond tolerance. For each game, the closing subsidy share is $100E^*(30)/v_{30}(N_{30})$ with that game's own grand-coalition cost. The mean share changed from $1.0431\%$ to $1.0393\%$ in Concentrated and from $2.2736\%$ to $2.2647\%$ in Fragmented. The largest absolute paired changes were $0.13634$ and $0.07823$ percentage points, respectively.

\section{Why the Rule Has Two Stages}
\label{app:qponly}

Call \emph{QP-only} the variant that drops stage one and minimizes
$\sum_i e_i(t)^2$ directly
over~\eqref{eq:abs_stability}--\eqref{eq:abs_nonneg}, without the budget
row~\eqref{eq:qp_budget}. Both rules minimize the same strictly convex objective
and so are single-valued, but over different sets: the two-stage rule returns
the minimum-norm point of the \emph{minimum-subsidy face}, QP-only that of the
\emph{whole polytope}. When the latter lies off that face, QP-only buys an
allocation closer to the Shapley value by paying more subsidy, as follows.

\paragraph{A three-agent instance.}
Let $N=\{1,2,3\}$ with $v(\{i\})=4$ for each $i$,
$v(\{1,2\})=v(\{1,3\})=4$, $v(\{2,3\})=6$ and $v(N)=8$. The game is
subadditive, and its core is empty: $x_1+x_2\le 4$ and $x_1+x_3\le 4$ give
$x_1+\sum_i x_i\le 8$, while $x_2+x_3\le 6$ gives $x_1\ge \sum_i x_i-6$, and at
$\sum_i x_i = 8$ these require $x_1\le 0$ and $x_1\ge 2$. Let agents 2 and 3 arrive before agent 1. Both have a preceding quote of $3$. At the last arrival the Shapley vector in agent order $(1,2,3)$ is
$\boldsymbol{\phi}=(2,3,3)$, so~\eqref{eq:abs_stability} reduces to
$e_1+e_2\ge 1$, $e_1+e_3\ge 1$ and $e_2+e_3\ge 0$, every singleton constraint
being slack. The two rules then part ways:

\begin{itemize}\itemsep2pt
\item two-stage: $E^*=1$ at $\mathbf{e}=(1,0,0)$, so $\mathbf{x}=(1,3,3)$ and
$\|\mathbf{e}\|_2=1$;
\item QP-only: $\mathbf{e}=(\tfrac23,\tfrac13,\tfrac13)$, so
$\sum_i e_i=\tfrac43$ and $\|\mathbf{e}\|_2=\sqrt{2/3}\approx 0.82$.
\end{itemize}

QP-only does sit closer to the Shapley value, but it costs the platform
$33.3\%$ more subsidy. The identity of Proposition~\ref{prop:stable-consistent},
$E^*=\sum_i e_i(t)=v_t(N_t)-\sum_i x_i(t)$, then fails: the grand-coalition
shortfall is $\tfrac43$ rather than the minimum $1$, so it is no longer the
constrained cost of stability. That identity is what~\eqref{eq:qp_budget}
protects, and it is why the two objectives are ordered rather than merged.

\section{Per-Run Timing of the Mechanism}
\label{app:timings}

Each of the 193 rows follows one DSFAP instance and arrival order through the final quote. The underlying run records are included with the code companion~\cite{cheng2026keepingcorecode}. The 40 market-structure runs comprise ten seeds in each of the three markets at $n=30$, plus ten Fragmented instances at $n=60$. The 92 sparse-network runs have $L\le10$, with 20 runs at each of $n=40,80,160,320$ and six each at $n=640,1{,}280$. At $L=28$ we timed nine orders on five instances, comprising two Homogeneous orders at $n=40$, six sparse orders at $n=100$ and one at $n=300$. The final two series replay the 30 matched instances of Table~\ref{tab:baselines} and the 22 original orders from Section~\ref{sec:order} on the same server. For the matched series we check all five rules against their recorded results. For the order series we check each agent's charge and the subsidy share at each arrival.

\paragraph{Timing conventions.}
The stages are elapsed seconds for lane-table construction and updates, Shapley aggregation, LP and QP solves, and the oracle calls that separate the LP and QP allocations. Wall time includes the initial build and the work of all arrivals, including solver overhead. The CPU column gives total process seconds. Independent checks run outside these totals and appear in the Audit column. In the market series the audit also checks capped Shapley. Matched rows time shared preparation and DSFAP's work.

For the market and matched series, Tables also includes preparing the lane factors and min-fill order. In the sparse, wide-lane and arrival-order series this preparation is timed inside Separation. When Shapley queries a cost table that is filled on demand, the packing time stays in the Shapley measurement. The original market study used different table-building schedules for exhaustive scans and elimination. Figure~\ref{fig:scalability}b compares paired calls using prebuilt costs.

\paragraph{Hardware, widths and shared builds.}
The mechanism used one core of an Intel Xeon Gold 6154 server with one CPLEX thread. Narrow sparse networks had final min-fill width 9. At $n=1{,}280$, three seeds with index and random arrival orders averaged $32.84$ minutes through the final quote and another $30.81$ minutes for independent certification. The wide sparse runs had width 27, and the wide Homogeneous instance had width 29. Each wide-lane instance shared one table build across its orders, using 96 workers at $n=40,100$ and 100 at $n=300$. Each row charges the full elapsed build once, followed by the one-core mechanism. The CPU total includes aggregate worker CPU time for building the tables. Disk loading is excluded. The 22 orders of the arrival-order study likewise share a single build, which is charged to each row. Summing rows with a shared build counts that work repeatedly.

At $n=100$, the longest of six wide sparse runs took $8.12$ hours. At $n=300$ the one random order (seed 42) used $777.54$ worker CPU-hours to build the tables in $7.96$ elapsed hours. Of the subsequent $11.35$ hours on one core, $11.31$ were spent in separation. Independent certification took another $3.54$ hours. Sparse runs with $L\le10$, Concentrated and Fragmented (including $n=60$) compute Shapley values exactly. In Homogeneous and the wide-lane series, lane updates with at most 16 active agents use exact Shapley values, and larger updates use 4,000 sampled permutations. In the separate dense-network Shapley benchmark, the maximum coordinate error divided by the largest absolute exact Shapley value was below $0.7\%$ at the five sizes with an exact reference. All timing series use exact separation for their FFD costs.

\begin{table*}[tp]
\centering\footnotesize

\caption{Market-structure runs. All times are in seconds.}
\label{tab:times-market-1}
\begin{tabular}{lrrlrrrrrrr}\toprule
Market & $n$ & Seed & Order & Tables & Shapley & LP/QP & Separation & Wall & CPU & Audit \\ \midrule
Conc. & 30 & 42 & index & 33.07 & 2.63 & 0.07 & 0.21 & 36.00 & 35.84 & 0.12 \\
Conc. & 30 & 43 & index & 32.93 & 2.50 & 0.10 & 0.25 & 35.79 & 35.62 & 0.11 \\
Conc. & 30 & 44 & index & 36.55 & 2.45 & 0.10 & 0.24 & 39.35 & 39.18 & 0.11 \\
Conc. & 30 & 45 & index & 31.09 & 2.48 & 0.09 & 0.24 & 33.90 & 33.74 & 0.11 \\
Conc. & 30 & 46 & index & 32.07 & 2.56 & 0.08 & 0.26 & 34.99 & 34.83 & 0.11 \\
Conc. & 30 & 47 & index & 35.44 & 2.43 & 0.08 & 0.20 & 38.17 & 37.98 & 0.11 \\
Conc. & 30 & 48 & index & 37.13 & 2.37 & 0.09 & 0.27 & 39.88 & 39.69 & 0.11 \\
Conc. & 30 & 49 & index & 38.22 & 2.39 & 0.08 & 0.25 & 40.95 & 40.77 & 0.11 \\
Conc. & 30 & 50 & index & 34.11 & 2.55 & 0.07 & 0.19 & 36.93 & 36.77 & 0.11 \\
Conc. & 30 & 51 & index & 35.77 & 2.63 & 0.09 & 0.26 & 38.77 & 38.58 & 0.12 \\
Frag. & 30 & 42 & index & 0.29 & 0.05 & 0.05 & 0.02 & 0.42 & 0.42 & 0.02 \\
Frag. & 30 & 43 & index & 0.28 & 0.05 & 0.05 & 0.02 & 0.41 & 0.41 & 0.02 \\
Frag. & 30 & 44 & index & 0.29 & 0.05 & 0.06 & 0.03 & 0.43 & 0.43 & 0.02 \\
Frag. & 30 & 45 & index & 0.30 & 0.05 & 0.06 & 0.03 & 0.44 & 0.44 & 0.02 \\
Frag. & 30 & 46 & index & 0.25 & 0.05 & 0.07 & 0.02 & 0.39 & 0.38 & 0.02 \\
Frag. & 30 & 47 & index & 0.54 & 0.05 & 0.07 & 0.03 & 0.70 & 0.69 & 0.02 \\
Frag. & 30 & 48 & index & 0.39 & 0.05 & 0.05 & 0.02 & 0.53 & 0.52 & 0.02 \\
Frag. & 30 & 49 & index & 0.28 & 0.05 & 0.06 & 0.03 & 0.42 & 0.42 & 0.02 \\
Frag. & 30 & 50 & index & 0.33 & 0.05 & 0.05 & 0.02 & 0.46 & 0.46 & 0.02 \\
Frag. & 30 & 51 & index & 0.62 & 0.06 & 0.08 & 0.03 & 0.81 & 0.79 & 0.03 \\
Hom. & 30 & 42 & index & 1193.4 & 184.8 & 0.07 & 1.81 & 1380.1 & 1376.5 & 1.75 \\
Hom. & 30 & 43 & index & 911.9 & 151.6 & 0.08 & 1.79 & 1065.3 & 1062.6 & 1.75 \\
Hom. & 30 & 44 & index & 1015.2 & 172.9 & 0.07 & 1.87 & 1190.1 & 1187.1 & 1.77 \\
Hom. & 30 & 45 & index & 1152.4 & 201.1 & 0.09 & 1.86 & 1355.5 & 1352.2 & 1.80 \\
Hom. & 30 & 46 & index & 1013.1 & 165.3 & 0.06 & 1.81 & 1180.3 & 1177.3 & 1.74 \\
Hom. & 30 & 47 & index & 1140.4 & 182.4 & 0.06 & 1.81 & 1324.7 & 1321.4 & 1.76 \\
Hom. & 30 & 48 & index & 1140.7 & 185.7 & 0.08 & 1.82 & 1328.3 & 1325.0 & 1.76 \\
Hom. & 30 & 49 & index & 905.0 & 167.7 & 0.07 & 1.85 & 1074.6 & 1071.9 & 1.78 \\
Hom. & 30 & 50 & index & 967.9 & 170.3 & 0.07 & 1.83 & 1140.1 & 1137.2 & 1.78 \\
Hom. & 30 & 51 & index & 1059.6 & 170.4 & 0.09 & 1.80 & 1231.9 & 1228.8 & 1.74 \\
Frag. & 60 & 42 & index & 161.9 & 26.74 & 0.14 & 0.39 & 189.2 & 188.6 & 0.35 \\
Frag. & 60 & 43 & index & 138.4 & 27.27 & 0.13 & 0.40 & 166.2 & 165.7 & 0.36 \\
Frag. & 60 & 44 & index & 150.1 & 26.76 & 0.13 & 0.38 & 177.4 & 176.8 & 0.35 \\
Frag. & 60 & 45 & index & 150.7 & 26.85 & 0.13 & 0.39 & 178.1 & 177.6 & 0.36 \\
Frag. & 60 & 46 & index & 137.9 & 26.77 & 0.14 & 0.40 & 165.2 & 164.7 & 0.36 \\
Frag. & 60 & 47 & index & 152.3 & 26.73 & 0.13 & 0.38 & 179.5 & 178.9 & 0.35 \\
Frag. & 60 & 48 & index & 153.2 & 26.73 & 0.13 & 0.38 & 180.5 & 179.9 & 0.35 \\
Frag. & 60 & 49 & index & 138.9 & 26.67 & 0.12 & 0.39 & 166.1 & 165.5 & 0.35 \\
Frag. & 60 & 50 & index & 163.1 & 26.64 & 0.14 & 0.42 & 190.3 & 189.8 & 0.36 \\
Frag. & 60 & 51 & index & 157.6 & 26.91 & 0.14 & 0.39 & 185.0 & 184.4 & 0.35 \\
\bottomrule\end{tabular}
\end{table*}

\begin{table*}[tp]
\centering\footnotesize

\caption{Sparse-network runs ($L\le10$), part 1 of 3. All times are in seconds.}
\label{tab:times-sparse-1}
\begin{tabular}{lrrlrrrrrrr}\toprule
Market & $n$ & Seed & Order & Tables & Shapley & LP/QP & Separation & Wall & CPU & Audit \\ \midrule
Sparse & 40 & 42 & index & 0.85 & 0.16 & 0.09 & 0.31 & 1.42 & 1.40 & 0.28 \\
Sparse & 40 & 42 & random & 0.87 & 0.16 & 0.08 & 0.19 & 1.30 & 1.30 & 0.16 \\
Sparse & 40 & 43 & index & 0.47 & 0.16 & 0.07 & 0.30 & 1.02 & 1.01 & 0.28 \\
Sparse & 40 & 43 & random & 0.48 & 0.16 & 0.08 & 0.19 & 0.91 & 0.91 & 0.14 \\
Sparse & 40 & 44 & index & 1.04 & 0.18 & 0.11 & 0.33 & 1.67 & 1.65 & 0.28 \\
Sparse & 40 & 44 & random & 0.66 & 0.16 & 0.09 & 0.18 & 1.10 & 1.09 & 0.14 \\
Sparse & 40 & 45 & index & 0.52 & 0.16 & 0.09 & 0.32 & 1.10 & 1.09 & 0.28 \\
Sparse & 40 & 45 & random & 0.54 & 0.16 & 0.07 & 0.18 & 0.96 & 0.96 & 0.15 \\
Sparse & 40 & 46 & index & 0.47 & 0.16 & 0.09 & 0.31 & 1.03 & 1.01 & 0.27 \\
Sparse & 40 & 46 & random & 0.80 & 0.16 & 0.08 & 0.20 & 1.25 & 1.24 & 0.16 \\
Sparse & 40 & 47 & index & 0.53 & 0.16 & 0.08 & 0.32 & 1.09 & 1.09 & 0.27 \\
Sparse & 40 & 47 & random & 0.54 & 0.16 & 0.07 & 0.19 & 0.97 & 0.97 & 0.15 \\
Sparse & 40 & 48 & index & 0.56 & 0.16 & 0.09 & 0.33 & 1.15 & 1.15 & 0.27 \\
Sparse & 40 & 48 & random & 0.65 & 0.16 & 0.09 & 0.17 & 1.08 & 1.06 & 0.14 \\
Sparse & 40 & 49 & index & 0.52 & 0.15 & 0.07 & 0.29 & 1.05 & 1.05 & 0.27 \\
Sparse & 40 & 49 & random & 0.53 & 0.16 & 0.10 & 0.19 & 1.00 & 0.99 & 0.16 \\
Sparse & 40 & 50 & index & 0.59 & 0.17 & 0.09 & 0.33 & 1.20 & 1.18 & 0.29 \\
Sparse & 40 & 50 & random & 0.62 & 0.16 & 0.08 & 0.18 & 1.04 & 1.04 & 0.13 \\
Sparse & 40 & 51 & index & 0.60 & 0.15 & 0.08 & 0.30 & 1.14 & 1.13 & 0.27 \\
Sparse & 40 & 51 & random & 0.59 & 0.15 & 0.08 & 0.20 & 1.04 & 1.04 & 0.16 \\
Sparse & 80 & 42 & index & 1.10 & 0.34 & 0.21 & 1.59 & 3.27 & 3.24 & 1.46 \\
Sparse & 80 & 42 & random & 2.16 & 0.66 & 0.28 & 1.79 & 4.93 & 4.91 & 1.55 \\
Sparse & 80 & 43 & index & 1.09 & 0.35 & 0.18 & 1.68 & 3.34 & 3.31 & 1.55 \\
Sparse & 80 & 43 & random & 2.23 & 0.60 & 0.28 & 1.57 & 4.71 & 4.68 & 1.40 \\
Sparse & 80 & 44 & index & 1.02 & 0.35 & 0.19 & 1.63 & 3.22 & 3.19 & 1.49 \\
Sparse & 80 & 44 & random & 2.07 & 0.70 & 0.31 & 1.72 & 4.85 & 4.81 & 1.54 \\
Sparse & 80 & 45 & index & 1.12 & 0.35 & 0.20 & 1.62 & 3.32 & 3.29 & 1.48 \\
Sparse & 80 & 45 & random & 1.13 & 0.35 & 0.17 & 0.91 & 2.59 & 2.58 & 0.80 \\
Sparse & 80 & 46 & index & 2.46 & 0.52 & 0.30 & 2.14 & 5.46 & 5.42 & 1.89 \\
Sparse & 80 & 46 & random & 2.03 & 0.35 & 0.23 & 0.99 & 3.63 & 3.60 & 0.80 \\
Sparse & 80 & 47 & index & 1.11 & 0.33 & 0.18 & 1.58 & 3.24 & 3.21 & 1.46 \\
Sparse & 80 & 47 & random & 1.05 & 0.33 & 0.19 & 0.92 & 2.53 & 2.50 & 0.75 \\
Sparse & 80 & 48 & index & 1.57 & 0.34 & 0.21 & 1.66 & 3.82 & 3.79 & 1.53 \\
Sparse & 80 & 48 & random & 1.13 & 0.34 & 0.19 & 0.92 & 2.61 & 2.59 & 0.80 \\
Sparse & 80 & 49 & index & 1.28 & 0.34 & 0.22 & 1.62 & 3.49 & 3.46 & 1.47 \\
Sparse & 80 & 49 & random & 2.16 & 0.46 & 0.29 & 1.24 & 4.19 & 4.17 & 1.00 \\
Sparse & 80 & 50 & index & 1.12 & 0.34 & 0.16 & 1.58 & 3.22 & 3.20 & 1.47 \\
Sparse & 80 & 50 & random & 2.26 & 0.36 & 0.23 & 0.95 & 3.83 & 3.80 & 0.81 \\
Sparse & 80 & 51 & index & 2.08 & 0.35 & 0.17 & 1.64 & 4.27 & 4.25 & 1.48 \\
Sparse & 80 & 51 & random & 1.23 & 0.34 & 0.19 & 0.91 & 2.71 & 2.68 & 0.77 \\
\bottomrule\end{tabular}
\end{table*}

\begin{table*}[tp]
\centering\footnotesize

\caption{Sparse-network runs ($L\le10$), part 2 of 3. All times are in seconds.}
\label{tab:times-sparse-2}
\begin{tabular}{lrrlrrrrrrr}\toprule
Market & $n$ & Seed & Order & Tables & Shapley & LP/QP & Separation & Wall & CPU & Audit \\ \midrule
Sparse & 160 & 42 & index & 4.68 & 1.03 & 0.55 & 10.51 & 16.88 & 16.79 & 9.72 \\
Sparse & 160 & 42 & random & 2.26 & 0.71 & 0.45 & 5.31 & 8.82 & 8.76 & 4.60 \\
Sparse & 160 & 43 & index & 2.49 & 0.69 & 0.45 & 8.71 & 12.42 & 12.35 & 8.04 \\
Sparse & 160 & 43 & random & 2.49 & 0.71 & 0.47 & 5.09 & 8.84 & 8.80 & 4.58 \\
Sparse & 160 & 44 & index & 2.13 & 0.69 & 0.44 & 8.60 & 11.94 & 11.88 & 8.06 \\
Sparse & 160 & 44 & random & 2.14 & 0.69 & 0.42 & 4.97 & 8.29 & 8.25 & 4.44 \\
Sparse & 160 & 45 & index & 2.22 & 0.70 & 0.46 & 8.48 & 11.94 & 11.87 & 7.99 \\
Sparse & 160 & 45 & random & 2.23 & 0.70 & 0.42 & 5.22 & 8.66 & 8.61 & 4.66 \\
Sparse & 160 & 46 & index & 2.00 & 0.69 & 0.49 & 8.88 & 12.14 & 12.07 & 7.99 \\
Sparse & 160 & 46 & random & 2.05 & 0.72 & 0.49 & 5.32 & 8.65 & 8.61 & 4.81 \\
Sparse & 160 & 47 & index & 2.13 & 0.73 & 0.51 & 9.06 & 12.52 & 12.46 & 8.44 \\
Sparse & 160 & 47 & random & 2.15 & 0.75 & 0.48 & 5.39 & 8.86 & 8.81 & 4.79 \\
Sparse & 160 & 48 & index & 2.18 & 0.69 & 0.43 & 8.64 & 12.03 & 11.98 & 8.01 \\
Sparse & 160 & 48 & random & 4.17 & 0.73 & 0.47 & 5.38 & 10.82 & 10.76 & 4.63 \\
Sparse & 160 & 49 & index & 2.45 & 0.75 & 0.52 & 9.22 & 13.03 & 12.97 & 8.50 \\
Sparse & 160 & 49 & random & 4.63 & 0.71 & 0.66 & 5.75 & 11.86 & 11.80 & 4.53 \\
Sparse & 160 & 50 & index & 2.36 & 0.71 & 0.48 & 8.95 & 12.59 & 12.52 & 8.28 \\
Sparse & 160 & 50 & random & 2.31 & 0.69 & 0.44 & 5.04 & 8.56 & 8.52 & 4.49 \\
Sparse & 160 & 51 & index & 2.21 & 0.69 & 0.41 & 8.50 & 11.89 & 11.83 & 7.98 \\
Sparse & 160 & 51 & random & 2.28 & 0.69 & 0.50 & 5.18 & 8.73 & 8.68 & 4.55 \\
Sparse & 320 & 42 & index & 9.41 & 1.60 & 1.26 & 49.16 & 61.67 & 61.42 & 46.41 \\
Sparse & 320 & 42 & random & 4.65 & 1.41 & 1.25 & 32.60 & 40.15 & 39.99 & 29.50 \\
Sparse & 320 & 43 & index & 4.37 & 1.41 & 1.17 & 48.43 & 55.61 & 55.39 & 45.87 \\
Sparse & 320 & 43 & random & 4.44 & 1.44 & 1.28 & 32.73 & 40.13 & 39.97 & 29.76 \\
Sparse & 320 & 44 & index & 4.75 & 1.39 & 1.21 & 48.66 & 56.24 & 56.04 & 46.08 \\
Sparse & 320 & 44 & random & 4.45 & 1.38 & 1.28 & 31.32 & 38.67 & 38.53 & 28.26 \\
Sparse & 320 & 45 & index & 4.53 & 1.53 & 1.27 & 53.98 & 61.56 & 61.33 & 51.16 \\
Sparse & 320 & 45 & random & 4.93 & 1.38 & 1.16 & 31.89 & 39.59 & 39.43 & 29.64 \\
Sparse & 320 & 46 & index & 4.45 & 1.42 & 1.20 & 49.33 & 56.64 & 56.42 & 46.35 \\
Sparse & 320 & 46 & random & 4.52 & 1.39 & 1.27 & 31.79 & 39.21 & 39.04 & 28.56 \\
Sparse & 320 & 47 & index & 4.62 & 1.45 & 1.26 & 49.99 & 57.55 & 57.34 & 47.04 \\
Sparse & 320 & 47 & random & 4.84 & 1.38 & 1.22 & 31.15 & 38.82 & 38.68 & 28.59 \\
Sparse & 320 & 48 & index & 6.75 & 1.42 & 1.27 & 49.24 & 58.92 & 58.69 & 46.17 \\
Sparse & 320 & 48 & random & 5.87 & 1.38 & 1.17 & 30.70 & 39.36 & 39.19 & 28.01 \\
Sparse & 320 & 49 & index & 4.81 & 1.48 & 1.27 & 49.93 & 57.72 & 57.50 & 47.17 \\
Sparse & 320 & 49 & random & 4.72 & 1.42 & 1.22 & 32.22 & 39.83 & 39.68 & 28.79 \\
Sparse & 320 & 50 & index & 4.69 & 1.44 & 1.26 & 50.44 & 58.07 & 57.86 & 47.44 \\
Sparse & 320 & 50 & random & 5.78 & 1.43 & 1.29 & 33.19 & 41.93 & 41.75 & 30.05 \\
Sparse & 320 & 51 & index & 4.93 & 1.41 & 1.24 & 48.77 & 56.58 & 56.37 & 46.28 \\
Sparse & 320 & 51 & random & 4.38 & 1.38 & 1.24 & 31.35 & 38.57 & 38.41 & 28.20 \\
\bottomrule\end{tabular}
\end{table*}

\begin{table*}[tp]
\centering\footnotesize

\caption{Sparse-network runs ($L\le10$), part 3 of 3. All times are in seconds.}
\label{tab:times-sparse-3}
\begin{tabular}{lrrlrrrrrrr}\toprule
Market & $n$ & Seed & Order & Tables & Shapley & LP/QP & Separation & Wall & CPU & Audit \\ \midrule
Sparse & 640 & 42 & index & 19.11 & 3.08 & 3.54 & 314.7 & 341.1 & 340.1 & 302.8 \\
Sparse & 640 & 42 & random & 9.17 & 2.85 & 3.75 & 220.3 & 236.8 & 236.1 & 206.3 \\
Sparse & 640 & 43 & index & 9.15 & 2.81 & 3.47 & 315.2 & 331.3 & 330.4 & 302.3 \\
Sparse & 640 & 43 & random & 9.05 & 2.82 & 3.59 & 212.4 & 228.6 & 227.9 & 201.0 \\
Sparse & 640 & 44 & index & 13.54 & 3.04 & 3.68 & 316.3 & 337.3 & 336.4 & 302.7 \\
Sparse & 640 & 44 & random & 9.14 & 2.81 & 3.57 & 220.3 & 236.6 & 235.9 & 204.8 \\
Sparse & 1280 & 42 & index & 18.82 & 5.75 & 11.67 & 2233.9 & 2272.5 & 2267.6 & 2160.6 \\
Sparse & 1280 & 42 & random & 18.46 & 5.94 & 13.11 & 1618.8 & 1659.1 & 1655.5 & 1521.6 \\
Sparse & 1280 & 43 & index & 18.10 & 6.12 & 12.38 & 2239.4 & 2278.5 & 2273.3 & 2173.0 \\
Sparse & 1280 & 43 & random & 18.73 & 5.95 & 13.00 & 1612.6 & 1653.0 & 1649.3 & 1525.9 \\
Sparse & 1280 & 44 & index & 18.24 & 5.84 & 12.50 & 2245.8 & 2284.8 & 2280.4 & 2177.3 \\
Sparse & 1280 & 44 & random & 19.08 & 6.01 & 13.29 & 1632.2 & 1673.3 & 1669.9 & 1532.7 \\
\bottomrule\end{tabular}
\end{table*}

\begin{table*}[tp]
\centering\footnotesize

\caption{Wide-lane runs ($L=28$). All times are in seconds.}
\label{tab:times-wide-1}
\begin{tabular}{lrrlrrrrrrr}\toprule
Market & $n$ & Seed & Order & Tables & Shapley & LP/QP & Separation & Wall & CPU & Audit \\ \midrule
Hom. & 40 & 42 & index & 4840.6 & 13.98 & 0.10 & 998.4 & 5853.0 & 452,954 & 501.9 \\
Hom. & 40 & 42 & random & 4840.6 & 14.82 & 0.10 & 682.6 & 5538.1 & 452,640 & 269.4 \\
Sparse & 100 & 42 & index & 8749.8 & 43.97 & 0.41 & 20,450 & 29,245 & 839,266 & 7607.3 \\
Sparse & 100 & 42 & random & 8749.8 & 65.79 & 0.41 & 5352.7 & 14,169 & 824,248 & 1405.7 \\
Sparse & 100 & 43 & index & 8391.0 & 42.07 & 0.37 & 16,339 & 24,773 & 803,140 & 7312.4 \\
Sparse & 100 & 43 & random & 8391.0 & 44.83 & 0.39 & 3485.8 & 11,922 & 790,331 & 1334.2 \\
Sparse & 100 & 44 & index & 9546.5 & 39.74 & 0.33 & 15,785 & 25,372 & 910,720 & 6968.3 \\
Sparse & 100 & 44 & random & 9546.5 & 42.94 & 0.41 & 5103.6 & 14,693 & 900,057 & 1342.3 \\
Sparse & 300 & 42 & random & 28,674 & 119.3 & 1.31 & 40,723 & 69,517 & 2,839,923 & 12,743 \\
\bottomrule\end{tabular}
\end{table*}

\begin{table*}[tp]
\centering\footnotesize

\caption{Matched Table 1 runs. All times are in seconds.}
\label{tab:times-matched-1}
\begin{tabular}{lrrlrrrrrrr}\toprule
Market & $n$ & Seed & Order & Tables & Shapley & LP/QP & Separation & Wall & CPU & Audit \\ \midrule
Conc. & 30 & 42 & index & 30.16 & 2.38 & 0.06 & 0.19 & 32.81 & 32.72 & 0.05 \\
Conc. & 30 & 46 & index & 26.17 & 2.35 & 0.09 & 0.23 & 28.85 & 28.78 & 0.05 \\
Conc. & 30 & 49 & index & 33.56 & 2.34 & 0.08 & 0.23 & 36.22 & 36.14 & 0.05 \\
Conc. & 30 & 50 & index & 30.38 & 2.34 & 0.06 & 0.17 & 32.96 & 32.88 & 0.05 \\
Conc. & 30 & 51 & index & 30.26 & 2.35 & 0.06 & 0.20 & 32.89 & 32.80 & 0.05 \\
Conc. & 30 & 52 & index & 30.46 & 2.35 & 0.07 & 0.22 & 33.11 & 33.02 & 0.05 \\
Conc. & 30 & 56 & index & 33.12 & 2.35 & 0.06 & 0.16 & 35.69 & 35.61 & 0.05 \\
Conc. & 30 & 57 & index & 32.46 & 2.35 & 0.06 & 0.20 & 35.08 & 35.00 & 0.05 \\
Conc. & 30 & 58 & index & 34.75 & 2.36 & 0.06 & 0.18 & 37.35 & 37.26 & 0.05 \\
Conc. & 30 & 60 & index & 29.41 & 2.36 & 0.08 & 0.21 & 32.08 & 32.00 & 0.05 \\
Frag. & 30 & 42 & index & 0.27 & 0.05 & 0.05 & 0.03 & 0.40 & 0.40 & 0.01 \\
Frag. & 30 & 43 & index & 0.26 & 0.05 & 0.05 & 0.03 & 0.39 & 0.39 & 0.01 \\
Frag. & 30 & 44 & index & 0.27 & 0.05 & 0.05 & 0.03 & 0.41 & 0.40 & 0.01 \\
Frag. & 30 & 45 & index & 0.28 & 0.05 & 0.06 & 0.03 & 0.42 & 0.42 & 0.01 \\
Frag. & 30 & 46 & index & 0.23 & 0.05 & 0.07 & 0.03 & 0.38 & 0.38 & 0.01 \\
Frag. & 30 & 47 & index & 0.26 & 0.05 & 0.08 & 0.03 & 0.42 & 0.41 & 0.01 \\
Frag. & 30 & 48 & index & 0.30 & 0.05 & 0.05 & 0.03 & 0.43 & 0.43 & 0.01 \\
Frag. & 30 & 49 & index & 0.25 & 0.05 & 0.05 & 0.03 & 0.38 & 0.38 & 0.01 \\
Frag. & 30 & 50 & index & 0.25 & 0.05 & 0.06 & 0.03 & 0.39 & 0.39 & 0.01 \\
Frag. & 30 & 51 & index & 0.27 & 0.05 & 0.05 & 0.03 & 0.40 & 0.40 & 0.01 \\
Hom. & 30 & 44 & index & 1014.9 & 170.8 & 0.09 & 2.42 & 1188.2 & 1185.4 & 1.12 \\
Hom. & 30 & 85 & index & 1047.1 & 176.5 & 0.09 & 2.09 & 1225.9 & 1223.1 & 1.01 \\
Hom. & 30 & 91 & index & 981.7 & 167.8 & 0.08 & 2.00 & 1151.6 & 1148.9 & 1.02 \\
Hom. & 30 & 93 & index & 1212.8 & 178.5 & 0.07 & 2.09 & 1393.5 & 1390.3 & 0.99 \\
Hom. & 30 & 105 & index & 1138.0 & 177.0 & 0.06 & 2.33 & 1317.4 & 1313.9 & 1.12 \\
Hom. & 30 & 122 & index & 1055.9 & 168.1 & 0.07 & 2.32 & 1226.5 & 1223.8 & 1.15 \\
Hom. & 30 & 132 & index & 1070.1 & 176.7 & 0.08 & 2.22 & 1249.1 & 1246.4 & 1.03 \\
Hom. & 30 & 134 & index & 1050.0 & 178.1 & 0.09 & 2.14 & 1230.4 & 1227.6 & 1.10 \\
Hom. & 30 & 135 & index & 1122.7 & 180.9 & 0.07 & 2.37 & 1306.1 & 1303.2 & 1.06 \\
Hom. & 30 & 141 & index & 930.9 & 168.6 & 0.07 & 2.08 & 1101.7 & 1099.2 & 1.05 \\
\bottomrule\end{tabular}
\end{table*}

\begin{table*}[tp]
\centering\footnotesize

\caption{Arrival-order runs on the instance of Section~\ref{sec:order}, labeled Realistic (R01--R20 index the saved random permutations). All times are in seconds.}
\label{tab:times-order-1}
\begin{tabular}{lrrlrrrrrrr}\toprule
Market & $n$ & Seed & Order & Tables & Shapley & LP/QP & Separation & Wall & CPU & Audit \\ \midrule
Realistic & 30 & 42 & large first & 3.38 & 0.38 & 0.08 & 0.08 & 3.93 & 3.91 & 0.05 \\
Realistic & 30 & 42 & small first & 3.38 & 0.38 & 0.07 & 0.05 & 3.89 & 3.88 & 0.03 \\
Realistic & 30 & 42 & R01 & 3.38 & 0.37 & 0.04 & 0.06 & 3.86 & 3.85 & 0.04 \\
Realistic & 30 & 42 & R02 & 3.38 & 0.38 & 0.05 & 0.06 & 3.88 & 3.87 & 0.04 \\
Realistic & 30 & 42 & R03 & 3.38 & 0.37 & 0.05 & 0.08 & 3.89 & 3.88 & 0.05 \\
Realistic & 30 & 42 & R04 & 3.38 & 0.38 & 0.06 & 0.06 & 3.89 & 3.88 & 0.04 \\
Realistic & 30 & 42 & R05 & 3.38 & 0.37 & 0.05 & 0.06 & 3.87 & 3.86 & 0.04 \\
Realistic & 30 & 42 & R06 & 3.38 & 0.38 & 0.05 & 0.06 & 3.88 & 3.87 & 0.04 \\
Realistic & 30 & 42 & R07 & 3.38 & 0.38 & 0.05 & 0.06 & 3.88 & 3.87 & 0.04 \\
Realistic & 30 & 42 & R08 & 3.38 & 0.38 & 0.05 & 0.06 & 3.87 & 3.86 & 0.04 \\
Realistic & 30 & 42 & R09 & 3.38 & 0.38 & 0.04 & 0.06 & 3.87 & 3.86 & 0.04 \\
Realistic & 30 & 42 & R10 & 3.38 & 0.38 & 0.04 & 0.06 & 3.87 & 3.86 & 0.04 \\
Realistic & 30 & 42 & R11 & 3.38 & 0.37 & 0.06 & 0.06 & 3.88 & 3.87 & 0.04 \\
Realistic & 30 & 42 & R12 & 3.38 & 0.37 & 0.04 & 0.06 & 3.86 & 3.85 & 0.04 \\
Realistic & 30 & 42 & R13 & 3.38 & 0.38 & 0.04 & 0.06 & 3.88 & 3.87 & 0.04 \\
Realistic & 30 & 42 & R14 & 3.38 & 0.37 & 0.04 & 0.07 & 3.88 & 3.87 & 0.04 \\
Realistic & 30 & 42 & R15 & 3.38 & 0.38 & 0.05 & 0.05 & 3.87 & 3.86 & 0.04 \\
Realistic & 30 & 42 & R16 & 3.38 & 0.37 & 0.04 & 0.06 & 3.86 & 3.85 & 0.04 \\
Realistic & 30 & 42 & R17 & 3.38 & 0.37 & 0.05 & 0.06 & 3.87 & 3.86 & 0.04 \\
Realistic & 30 & 42 & R18 & 3.38 & 0.37 & 0.05 & 0.06 & 3.87 & 3.86 & 0.04 \\
Realistic & 30 & 42 & R19 & 3.38 & 0.37 & 0.04 & 0.07 & 3.87 & 3.86 & 0.04 \\
Realistic & 30 & 42 & R20 & 3.38 & 0.36 & 0.04 & 0.06 & 3.86 & 3.85 & 0.04 \\
\bottomrule\end{tabular}
\end{table*}

\end{document}